\documentclass[final,3p,times]{elsarticle}
\usepackage{amssymb}
\usepackage{amsmath}
\usepackage[caption=false,font=normalsize,labelfont=sf,textfont=sf]{subfig}
\usepackage{multirow}
\usepackage[colorlinks,
            linkcolor=blue,
            urlcolor=black,
            anchorcolor=blue,
            citecolor=blue
            ]{hyperref}

\journal{Integration, the VLSI Journal}

\begin{document}

\begin{frontmatter}

\title{EchoChat: An Intelligent Audio SoC Featuring an Ultra-Low Latency, Low-Power Keyword Spotting Accelerator}

\author[inst1,inst2,inst3]{Huihong Liang}
\ead{lianghuihong2022@email.szu.edu.cn}
\author[inst1,inst2]{Longtao Huang}
\ead{2453044002@mails.szu.edu.cn}
\author[inst1,inst2]{Zhiyi Zeng}
\ead{2453044002@mails.szu.edu.cn}
\author[inst1,inst2]{Youquan Wang}
\ead{wangyouquan2022@email.szu.edu.cn}
\author[inst1,inst2]{Dongxuan Jia}
\ead{jiadongxuan2022@email.szu.edu.cn}
\author[inst1,inst2]{Shida Zhong\corref{cor1}}
\ead{shida.zhong@szu.edu.cn}
\author[inst3]{Luping Xiang}
\ead{luping.xiang@nju.edu.cn}
\author[inst3]{Kun Yang}
\ead{kunyang@nju.edu.cn}
\author[inst1,inst2]{Tao Yuan}
\ead{yuantao@szu.edu.cn}

\affiliation[inst1]{organization={College of Electronics and Information Engineering, Shenzhen University},
            city={Shenzhen},
            postcode={518060}, 
            state={Guangdong},
            country={China}}
\affiliation[inst2]{organization={State Key Laboratory of Radio Frequency Heterogeneous Integration (Shenzhen University)},
            city={Shenzhen},
            postcode={518060}, 
            state={Guangdong},
            country={China}}
% \affiliation[inst3]{organization={State Key Laboratory of Novel Software Technology, Nanjing University},
%             % addressline={}, 
%             city={Nanjing},
%             postcode={210008}, 
%             state={Jiangsu},
%             country={China}}
\affiliation[inst3]{organization={School of Intelligent Software and Engineering, Nanjing University},
            city={Suzhou},
            postcode={215163}, 
            state={Jiangsu},
            country={China}}

\cortext[cor1]{Corresponding author at: College of Electronics and Information Engineering, Shenzhen University, Shenzhen, 518060, Guangdong, China}

%% Abstract
\begin{abstract}
With the rising demand for voice-activated devices in the internet of things (IoT), optimizing keyword spotting (KWS) for minimal latency, power, and hardware cost remains a critical challenge. This paper introduces EchoChat, an intelligent system-on-chip (SoC) featuring an ultra-low latency, low-power KWS accelerator tailored for real-time voice interaction. We apply multi-dimensional optimizations to a lightweight KWS model, achieving a 98.3\% reduction in memory usage and a 98.2\% improvement in computation speed. Customized computations in the accelerator, including pipelining, sparsity, approximation, and aggressive diagonal computation, further boost efficiency. Post-layout simulations in a 40 nm CMOS process show that the KWS accelerator achieves 2.98 ms latency, 28.33 µW power consumption, and 0.28 mm$^2$ area. Compared with cutting-edge works, the accelerator provides a compact area and low latency. The EchoChat, with a compact 1.34 mm$^2$ footprint, delivers competitive performance among other IoT-oriented audio SoCs. Demonstrated on an FPGA prototype, EchoChat represents a significant advancement in energy-efficient, real-time voice processing, paving the way for smarter and more responsive embedded systems.
\end{abstract}


% \begin{highlights}
% \item A novel algorithm-hardware co-design approach to enhance system efficiency.
% \item An energy-efficient keyword spotting (KWS) accelerator for real-time voice processing.
% \item A compact and integrated SoC tailored for low-power IoT applications.
% \item ASIC post-layout simulation and in-depth analysis, with real-world validation through an FPGA prototype.
% \end{highlights}


\end{frontmatter}

\section{Introduction}
\label{sect_intro}
The growth of internet of things (IoT) and smart home technologies has driven the demand for intelligent voice interaction systems, enabling hands-free control of devices like smart speakers and virtual assistants. However, achieving real-time, accurate voice recognition presents challenges in latency, energy consumption, and hardware cost \cite{giraldo_2021_hardware}. Keyword spotting (KWS), which detects specific words or phrases in continuous audio, is essential for triggering voice-activated commands in always-on, low-power devices, making it a critical component of user-friendly voice interfaces.

Keyword spotting in IoT devices like smartphones, wearables, and vehicles is highly sensitive to latency and power consumption due to its always-on operation \cite{liu_2022_ultralow}. As a result, there is a shift from traditional CPU \cite{dinkel_2023_unified,qin_2023_bifsmnv2}, GPU \cite{syafalni_2024_efficient}, or MCU-based \cite{he_2016_adaptive,zhang_2018_hello} solutions to FPGA \cite{krishna_2024_raman,vitolo_2023_new} or dedicated chips \cite{giraldo_2018_laika,li_2020_ns-kws,liu_2020_22nm,bernardo_2020_ultratrail} for improved energy efficiency. Additionally, hardware-algorithm co-design can further enhance efficiency \cite{bernardo_2020_ultratrail,dbouk_2021_44-mj,shan_2023_aad-kws,yang_2024_5-mw}. While deep neural networks (DNNs) improve accuracy, they increase computational complexity, power usage, and latency, making them less suitable for resource-constrained IoT devices.

In \cite{bernardo_2020_ultratrail}, a TC-ResNet AI accelerator reduces inference operations using conditional computation and enhances energy efficiency with power gating, achieving 93\% accuracy for 10 keywords with 8.2 µW power and 0.2 mm$^2$ area. However, its 100 ms latency limits real-time applicability. Similarly, \cite{shan_2023_aad-kws} employs acoustic activity detection to lower power to 0.8 µW with 97.8\% accuracy for 2 keywords using depth wise separable convolution neural network (DSCNN), but suffers from 29.5 ms latency and increased area due to 3.6 kB on-chip memory. In \cite{yang_2024_5-mw}, a skip-RNN system-on-chip (SoC) optimizes power with dynamic gating and frame skipping, achieving 92.8\% accuracy for 5 keywords at 1.48 µW power, but it requires 18 kB of on-chip memory and has a latency of 16 ms. \cite{li_2021_ns-fdn} focuses on mixed-signal processing to avoid energy-consuming analog-to-digital converter (ADC), offering 95.2\% accuracy for 3 keywords and 0.21 ms latency in the NN stage, but at the cost of 4.38 mm$^2$ area and higher power consumption (122.3 µW) compared to other designs. Lastly, \cite{liu_2020_22nm} introduces a noise-aware KWS processor based on binarized weight networks, achieving 87.9\% accuracy for 10 keywords with 16 ms latency and 15.1 µW power consumption. Though its performance is relatively balanced, it demands 11 kB of on-chip memory, indicating room for further improvement. Overall, while the application of DNNs has improved KWS accuracy, their large parameter sizes and high computational demands increase latency, power, and chip area. Despite energy-focused optimizations in recent state-of-the-art (SOTA) works, the relatively high latency and substantial on-chip storage remain barriers for MCU-level SoCs in IoT scenarios, where minimal delays and compact hardware footprints are crucial.

In this work, we propose an ultra-low latency, low-power, lightweight KWS accelerator and a compact, highly integrated EchoChat SoC, where the KWS accelerator serves as a RISC-V coprocessor for efficient command recognition. Our designs are post-layout simulated in a 40 nm CMOS process and prototyped on FPGA, with a complete evaluation platform for performance testing. Unlike DNN-based methods, the accelerator employs a feature extractor (FE) + template classifier (TC) approach. Our contributions are summarized as follows.

\begin{enumerate}
\item{System Level: We adopt a hardware-algorithm co-design approach to optimize energy efficiency, with key improvements in model and hardware architecture for edge intelligence applications. Integrating the KWS accelerator into the SoC maximizes computational efficiency and leverages RISC-V processor's flexibility, meeting the needs of embedded voice processing.}
\item{Algorithm Level: For low latency, cost, and power in embedded KWS, a lightweight MFCC + VQ-DTW algorithm following the Query-by-Example (QbE) paradigm is used. Through data downsampling, algorithm simplification, and offline parameter optimization, memory usage is reduced by 98.3\% and processing speed is increased by 98.2\%.}
\item{Hardware Level: The KWS accelerator, based on the optimized algorithm, enhances efficiency with pipelining, sparsity, approximation, and aggressive diagonal computation. Post-layout simulations in 40 nm CMOS show that the accelerator achieves a compact area and low latency among SOTA works. The EchoChat SoC also shows competitive performance compared with other IoT-oriented audio SoCs.}
\end{enumerate}

The remainder of this article is organized as follows. Section~\ref{sect_model} describes the composition of the basic KWS system and our algorithm architecture. Section~\ref{sect_algorithm} discusses the optimization strategies of the FE and TC in the KWS algorithm. Section~\ref{sect_hardware} details the circuit design of the KWS accelerator and the EchoChat SoC, including the hardware optimization. Section~\ref{sect_experiment} presents the measurement results of algorithmic optimization, ASIC implementation, and the FPGA-based voice interaction evaluation platform. Finally, Section~\ref{sect_conclusion} concludes the paper.

\begin{figure}[!t]
\centering
\includegraphics[width=0.7\linewidth]{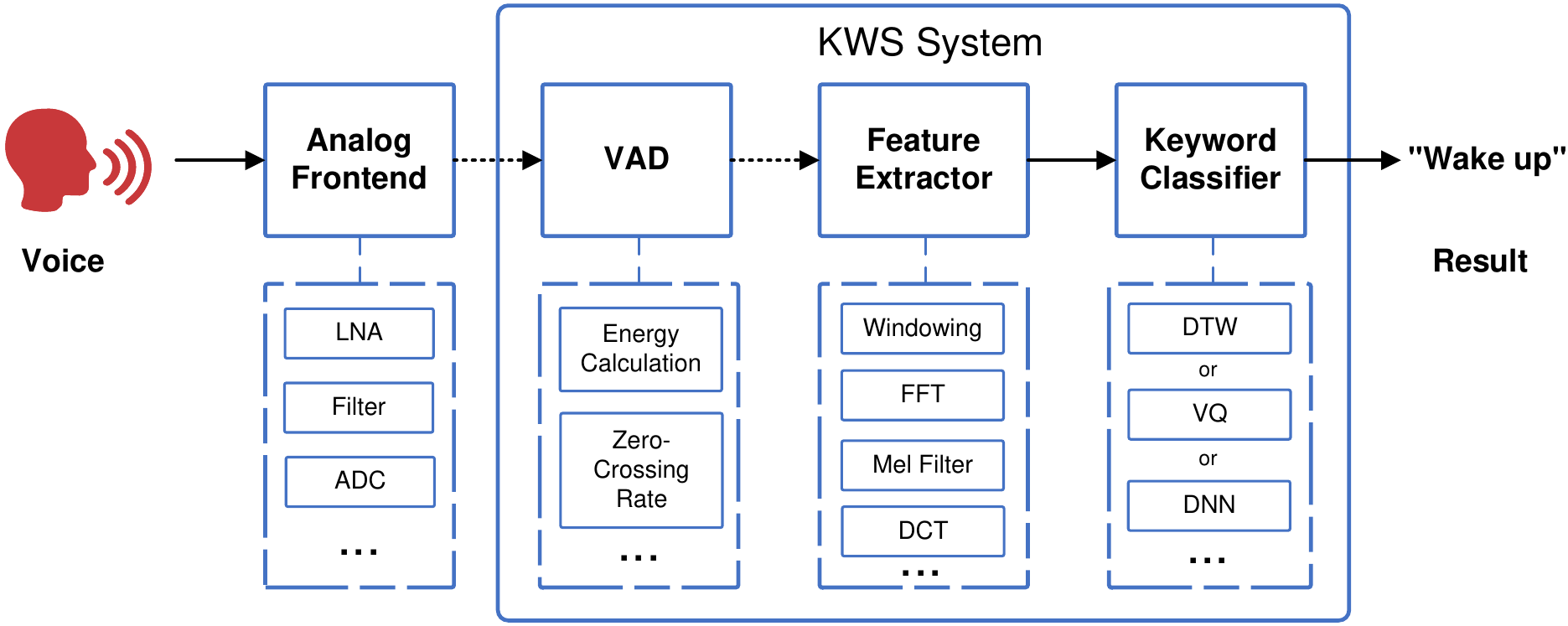}
\caption{Overview of basic KWS system.}
\label{fig_kwspipeline}
\end{figure}

\section{Model Architecture}
\label{sect_model}
Fig.~\ref{fig_kwspipeline} depicts the basic structure of a KWS system. It starts with an Analog Frontend (AFE) that processes incoming voice signals using a Low Noise Amplifier (LNA), filters, and an ADC. An optional Voice Activity Detection (VAD) module identifies speech segments by analyzing energy levels and zero-crossing rates, reducing the processing of non-speech parts. In this work, VAD is introduced as part of the general KWS pipeline, while the proposed accelerator focuses on the feature extraction and keyword classification path. The Feature Extractor (FE) then transforms the speech into feature representations using methods like pre-emphasis, FFT, Mel filter banks, and DCT. These features are fed into the Keyword Classifier, which employs QbE or DNN methods to detect specific keywords, ultimately triggering a ``wake-up'' signal upon recognition.

\begin{figure}[!t]
\centering
\includegraphics[width=0.65\linewidth]{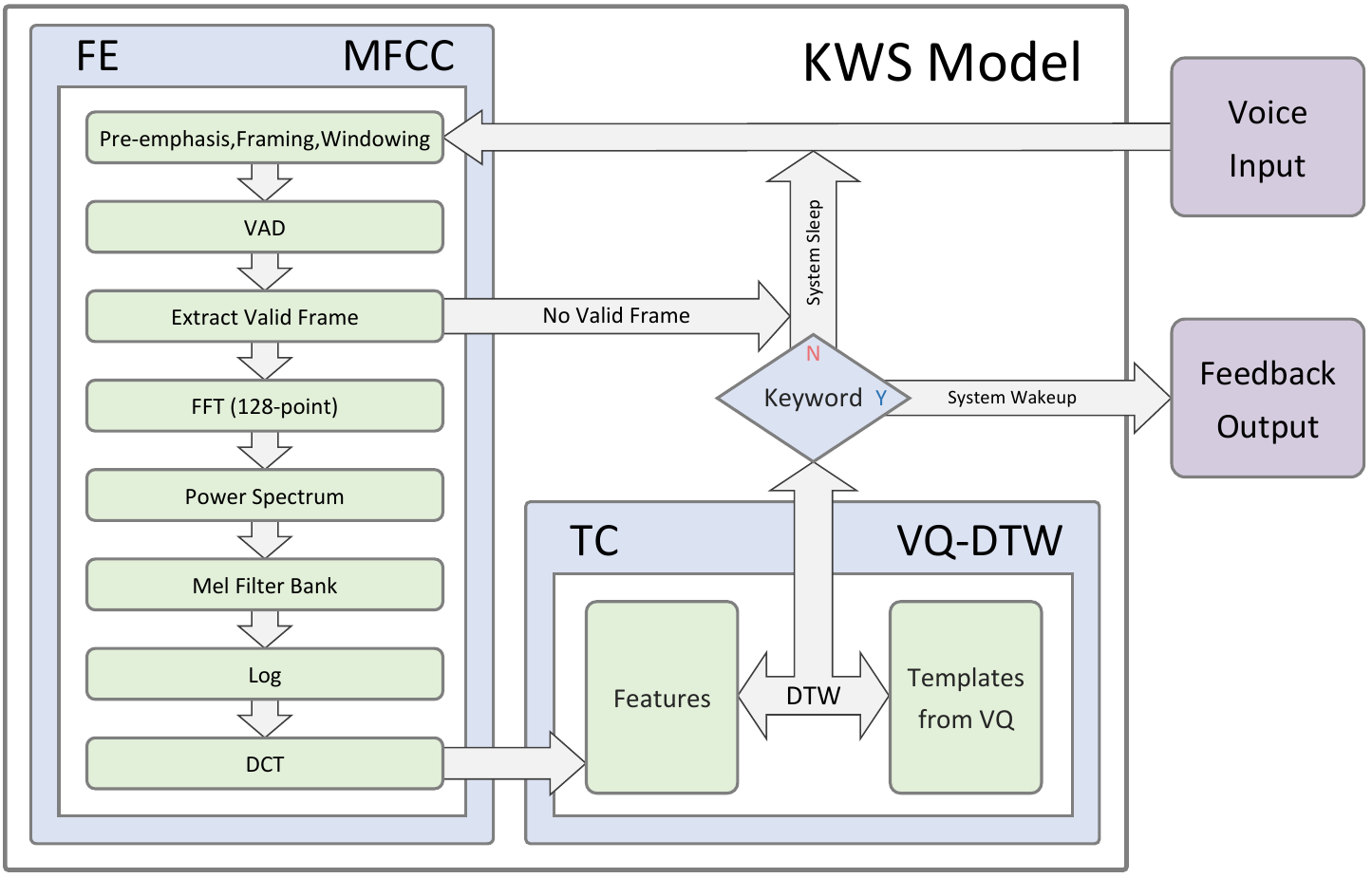}
\caption{Architecture of the KWS algorithm model.}
\label{fig_algorithm}
\end{figure}

As illustrated in the basic KWS system pipeline in Fig.~\ref{fig_kwspipeline}, our KWS algorithm also consists of two stages: the FE and the Classifier. The FE extracts features from the speech input, which are then analyzed by the TC to detect target keywords. Upon detection, the system triggers actions such as waking up or providing a voice reply; otherwise, it remains on standby for the next input. The overall KWS algorithm architecture is shown in Fig.~\ref{fig_algorithm}. The FE employs the widely-used Mel-Frequency Cepstral Coefficients (MFCC) method. To ensure real-time processing, low power consumption, and a compact footprint—challenges often faced by DNN models—a template-matching-based Template Classifier (TC) is employed, incorporating Vector Quantization (VQ) and Dynamic Time Warping (DTW) techniques.

\subsection{Feature Extractor}
\subsubsection{Preprocessing}
The input audio signal undergoes Pre-emphasis, Framing, and Windowing. Pre-emphasis balances the spectrum by boosting high frequencies with a high-pass filter: 
\begin{equation}
y(n) = x(n) - \alpha \cdot x(n-1)\label{eq_preemphasis}
\end{equation}
where $x(n)$ is the input signal, $y(n)$ is the output signal, and $\alpha$ is 0.97. Next, the signal is segmented into 128-sample frames to capture the time-varying nature of speech: 
\begin{equation}
% \begin{aligned}
f_K(k) = y(n), \; n = N \cdot K + k, \; 0 \leq k < N
% & K = 0, 1, \dots, \lceil \frac{n}{N} \rceil
% \end{aligned}
\label{eq_framing}
\end{equation}
where $f_K(k)$ represents the framed signal of the $K$-th frame, $k$ is the sample index within the frame, and $N$ denotes the length of each frame (128 in this case). Each frame is then multiplied by a Hamming window to minimize discontinuities: 
% \begin{equation}
% w(k) = 0.54 - 0.46 \cdot cos(\frac{2 \pi k}{N - 1})\label{eq_windowing1}
% \end{equation}
\begin{equation}
W_K(k) = w(k) \cdot f_K(k)\label{eq_windowing2}
\end{equation}
where $w(k)$ is the window function. This ensures smooth transitions between frames and reduces spectral leakage during further analysis.

\subsubsection{VAD and Extract Valid Frame}
Voice Activity Detection (VAD) identifies speech frames by analyzing frame energy:
\begin{equation}
E_K = \sum_{k=0}^{N-1} |W_K(k)|^2\label{eq_vad}
\end{equation}
\begin{equation}
V_K(k) = \{ W_K(k) \mid E_K > E_{\textit{VAD}} \}\label{eq_extractvalidframe}
\end{equation}
where $E_{\textit{VAD}}$ is a predefined energy threshold. Frames with energy $E_K$ above $E_{\textit{VAD}}$ are considered valid and included in the set $V_K(k)$. When VAD is not enabled, all fixed-length frames are passed to the subsequent MFCC pipeline, and $V_K(k)$ is equivalent to $W_K(k)$.

\subsubsection{Fast Fourier Transform (FFT)}
A 128-point FFT converts extracted frames into the frequency domain $X_K(m)$ (Eq.~\eqref{eq_fft}), where $m$ is the frequency bin index. The size of 128-point captures essential speech characteristics while minimizing processing time and resource usage.
\begin{equation}
X_K(m) = \sum_{k=0}^{N-1} V_K(k) \cdot e^{-j 2\pi \frac{m k}{N}}, 0 \leq m \leq N - 1
\label{eq_fft}
\end{equation}

\subsubsection{Power Spectrum}
The power spectrum is computed as Eq.~\eqref{eq_power}. It reveals the signal's power distribution across different frequency bands, aiding subsequent feature extraction. Due to FFT symmetry, the power spectrum is computed only for the first $(N/2 + 1)$ frequency bins.
\begin{equation} 
P_K(m) = |X_K(m)|^2, \; 0 \leq m \leq \frac{N}{2}\label{eq_power}
\end{equation}

\subsubsection{Mel Filter Bank}
The power spectrum is processed through a bank of triangular filters on the Mel scale, as shown in Eq.~\eqref{eq_mel}. The Mel scale mimics human auditory perception, emphasizing lower frequencies more densely. The resulting Mel-filtered coefficients highlight essential features for accurate keyword detection.
\begin{equation}
Y_K(q) = \sum_{m=0}^{N/2} P_K(m) \cdot H_q(m), \; q = 0, 1, \dots, Q\label{eq_mel}
\end{equation}
where $Y_K(q)$ is the output of the $q$-th Mel filter with weight $H_q(m)$, and $Q$ represents the number of Mel filters (20 in this case).

\subsubsection{Log}
A logarithmic function is applied to compress the Mel-filtered coefficients and simulate the human ear's sensitivity to amplitude:
\begin{equation}
Z_K(q) = \log(Y_K(q))\label{eq_log}
\end{equation}

\subsubsection{Discrete Cosine Transform (DCT)}
Finally, the DCT is applied to decorrelate features, compressing most of the signal's information into a smaller set of coefficients known as MFCCs. This reduces data dimensionality while retaining essential features for keyword recognition, with the signal's energy concentrated in the lower-order coefficients. The DCT is expressed as:
\begin{equation}
C_K(i) = \sum_{q=0}^{Q-1} Z_K(q) \cdot \cos\left[\frac{\pi}{Q} \cdot \left(q - \frac{1}{2}\right) \cdot i\right]
\label{eq_dct}
\end{equation}
here, $C_K(i)$ represents the MFCCs for the $K$-th frame, where $i$ ranges from $1$ to $L$, with $L$ denoting the order of MFCC (13 in this case).

\subsection{Template Classifier}
\begin{figure}[!t]
\centering
\includegraphics[width=0.65\linewidth]{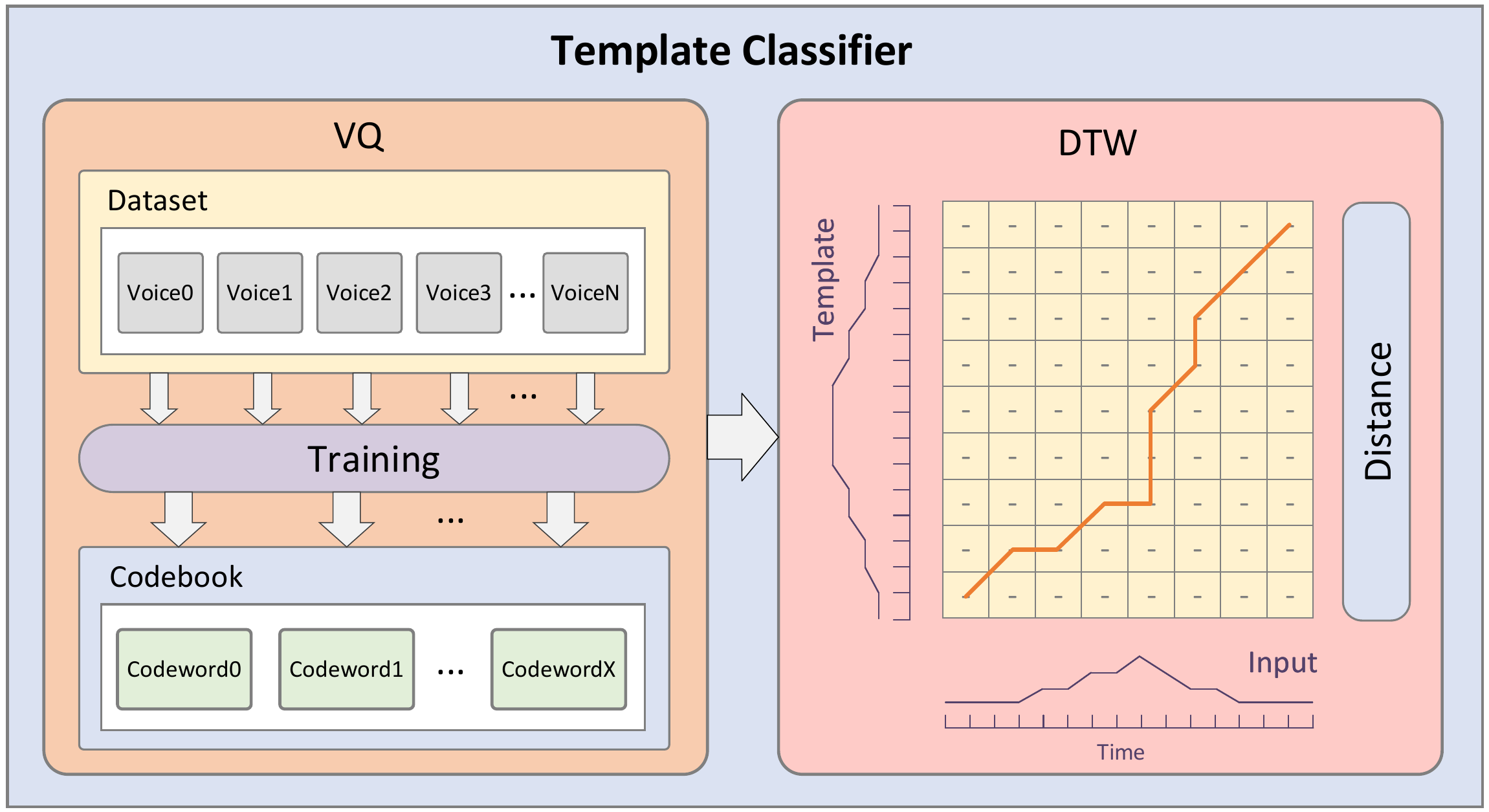}
\caption{Workflow of Template Classifier.}
\label{fig_tc}
\end{figure}

Building on the compact features from the MFCC algorithm, the VQ-DTW-based TC stage identifies keywords. As shown in Fig.~\ref{fig_tc}, VQ is performed to create representative templates that serve as keyword references. DTW then matches incoming FE features against these templates by calculating distances to detect keywords.

\subsubsection{Vector Quantization (VQ)}
VQ is a technique used in signal processing and pattern recognition to reduce input dimensionality. In our TC, VQ clusters the extracted MFCC features from the training dataset into a finite set of keyword-specific codebooks, with each codeword representing a template. During classification, input features are matched to the closest codeword, enabling efficient keyword recognition. The VQ workflow involves specifying target keywords in a large dataset, extracting MFCC features from multiple speech samples containing these keywords, and applying a clustering method (we use k-means) to group similar feature vectors into clusters. The centroid of each cluster becomes a codeword in the codebook, serving as a template for the corresponding keyword. VQ offers scalability, supporting the recognition of multiple keywords. Additionally, VQ effectively compresses data by clustering similar features into codewords, making it suitable for resource-constrained IoT systems.

\subsubsection{Dynamic Time Warping (DTW)}
\begin{figure}[!t]
\centering
\includegraphics[width=0.65\linewidth]{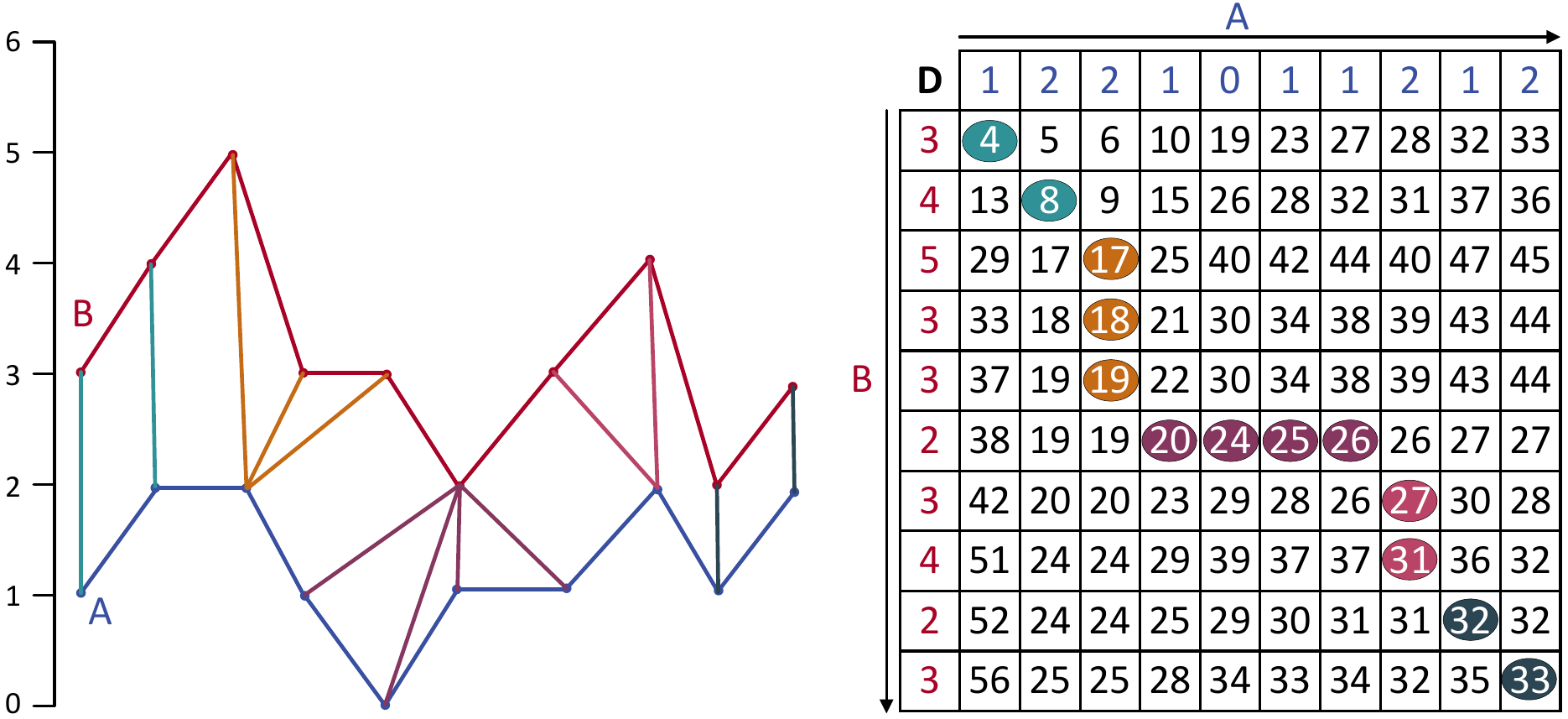}
\caption{Illustration of the DTW computation mechanism.}
\label{fig_dtwillustration}
\end{figure}

DTW is a pattern-matching algorithm that compares sequences with varying speeds or timings. Its computational mechanism is illustrated in Fig.~\ref{fig_dtwillustration} \cite{al-naymat_2012_sparsedtw}. In speech processing, DTW measures the similarity between two sequences by aligning them to minimize distance, as shown in Eq.~\eqref{eq_dtw3}, making it effective for handling variations in speaking speed and accents. In our DTW implementation, the algorithm first aligns the input feature sequence with the stored template by warping their time axes. Next, a cost matrix is used to calculate the cumulative distance between each point in the input and template sequences, identifying the path with the minimum total distance. Classification then determines if the computed distance falls below a predefined threshold, indicating the presence of a keyword. Fine-tuning this threshold ensures robust and accurate recognition despite speech pattern variations.
\begin{equation}
D(i, j) = d(a_i, b_j) + \min \begin{cases} D(i-1, j), \\ D(i, j-1), \\ D(i-1, j-1) \end{cases}\label{eq_dtw3}
\end{equation}
where $a_i$ and $b_j$ represent the MFCCs in the $i$-th frame of the input audio signal and the $j$-th frame of the template signal, respectively. $d(a_i, b_j)$ is the Euclidean distance between $a_i$ and $b_j$. The cumulative distance $D(i, j)$ represents the minimum total distance between the subsequences $a_0, \dots, a_i$ and $b_0, \dots, b_j$.

Unlike DNNs, DTW does not require a training phase, simplifying implementation by directly using stored templates for matching. However, traditional DTW relies on templates from limited recordings\cite{muda_2010_voice}, which is difficult to cover the diversity of speech patterns (e.g., speed, tone, accent). To enhance accuracy, our algorithm leverages VQ to generate more representative templates through a training and fitting process. Additionally, DTW's computational complexity of $O(n^2)$ ($n$ is the sequence length) and high memory usage for the cost matrix pose challenges for low-end devices. Accordingly, we introduce algorithmic and circuit-level optimizations to streamline DTW computation, detailed in Section~\ref{sect_algorithm} and \ref{sect_hardware}.

\section{Algorithm Optimization}
\label{sect_algorithm}
Although the combination of MFCC for FE and VQ-DTW for TC provides a lightweight and effective solution for KWS, the algorithm incorporates complex trigonometric functions, matrix operations, and exponential calculations. These complexities hinder deployment on embedded platforms with limited resources. Specifically, deploying the original algorithm on VeriSilicon's ZSPNano Tiny DSP \cite{zspnano} and Nuclei's open-source E203 RISC-V \cite{e203_github} resulted in unacceptable processing times of over 100 s and 47 s, respectively, for recognizing 1-second (1-s) speech inputs. To overcome these challenges, several optimization strategies are employed to reduce computational complexity, minimize memory usage, and accelerate processing without significantly compromising accuracy.

\subsection{Data Downsampling}
Embedded voice sampling rates typically range from 8 kHz to 96 kHz, balancing speech quality and auditory perception. Higher rates enhance quality but increase data volume. Reducing the sampling rate from 16 kHz to 4 kHz effectively lowers data processing requirements, decreasing computational load and power consumption in both the FE and TC stages. In our experiments, PCM data is collected at various sampling rates and converted to WAV files. While 96 kHz provides the clearest speech, MFCC computations require over 1 MB of memory, exceeding the capacities of most edge processors (e.g., ZSPNano and E203 have 256 KB and 64 KB of data memory, respectively). Sampling at 8 kHz and 4 kHz introduce some noise but significantly reduce memory usage to approximately 113 KB and 61 KB, respectively. Sampling below 2 kHz results in substantial speech information loss, adversely affecting recognition accuracy. Thus, a 4 kHz sampling rate is chosen in our solution to capture essential speech features while minimizing data storage. To accommodate various AFEs, our solution employs a decimation filter for downsampling. Applying 4:1 decimation to 16 kHz data effectively reduces the sampling rates to 4 kHz. This method proved to be straightforward and efficient in our experiments.

\subsection{Algorithm Simplification}
The original algorithms contain redundant components that impose a significant computational burden on the system. To address these bottlenecks, we deploy several simplification strategies targeting the most resource-intensive parts of the algorithms. Frame overlapping is used in conventional MFCC to enhance feature continuity, which doubles the number of frames with a 50\% overlap, thereby increasing computational load and storage. Furthermore, traditional MFCC algorithms compute dynamic features by applying first and second-order differences to capture temporal changes, which multiplies the feature dimensionality and computational complexity. To alleviate these challenges, we eliminate frame overlapping and rely exclusively on static MFCC features. Experiments show that this approach maintains robust recognition accuracy, offering an effective trade-off for resource-constrained platforms.

The original DTW requires constructing a large cost matrix for path backtracking and distance calculation, as shown in Eq.~\eqref{eq_dtw3}. At a 4 kHz sampling rate, 1-s speech comprises approximately 32 frames, each with 128 PCM data points. After MFCC processing, this results in 32 frames, each represented by a 13-dimensional feature vector. Comparing each frame with every template frame requires a 416 $\times$ 416 cost matrix, consuming around 680 KB of memory—prohibitive for most embedded platforms. To mitigate this, we simplify DTW by removing path backtracking and adopting a fixed diagonal path strategy, which aligns the input feature sequence directly with the template without warping:
\begin{equation}
D = \sum_{i=0}^{K-1} d(a_i, b_i)\label{eq_dtwlite}
\end{equation}
where $a_i$ and $b_i$ are the MFCC coefficients of the $i$-th frame from the input and template, respectively. $D$ is the cumulative distance, with $d(a_i, b_i)$ denoting the Euclidean distance between $a_i$ and $b_i$. Although this approach sacrifices robustness to temporal variations, it simplifies DTW computation to operating on two 32 $\times$ 13 matrices. This reduces memory usage by over 99\% and lowers computational complexity from $O(n^2)$ to $O(n)$. More importantly, considering the circuit design of the accelerator, this mechanism is highly hardware-friendly.

% \begin{figure}[!t]
% \centering
% \includegraphics[width=\linewidth]{Figure_DTW_Optimization}
% \caption{Illustration of DTW Simplification.}
% \label{fig_dtwoptimization}
% \end{figure}

\subsection{Offline Parameter Optimization}
The MFCC algorithm's FFT and DCT stages involve complex trigonometric computations, while the Windowing and Mel Filter Bank stages generate numerous parameters, adding to the computational load. However, once the sampling rate and frame length are set, these parameters become constants that can be precomputed and stored, eliminating runtime calculations during KWS and enabling direct retrieval from memory. For a sampling rate of 4 kHz and a frame length of 128, the Hamming window coefficients, Mel filter weights, FFT twiddle factors, and DCT cosine values are precomputed and stored. Furthermore, quantization is applied to minimize memory usage and floating-point (fp) computational overhead. Analysis reveals that most fp variables in MFCC computations range between -1.0 and 1.0 and exhibit sparsity, making fp16 or fp32 formats inefficient. In our implementation, parameters in the Pre-emphasis, FFT, and DCT stages are quantized to int8, reducing storage by approximately 75\%. Integer operations also align with the weak fp capabilities of edge processors. To mitigate potential precision loss, appropriate scaling factors and fine-tuning are introduced.

\section{Hardware Architecture}
\label{sect_hardware}
Building upon the optimized lightweight algorithm, we design a KWS accelerator through hardware-algorithm co-design to achieve ultra-low latency and low power consumption. Additionally, a configurable Audio I/O module is developed for handling voice input and output. These components are seamlessly integrated into a compact SoC, tailored for efficient voice interaction in IoT applications. This section details the hardware design of each component, highlighting key features and innovative optimizations.

\begin{figure}[!t]
\centering
\includegraphics[width=\linewidth]{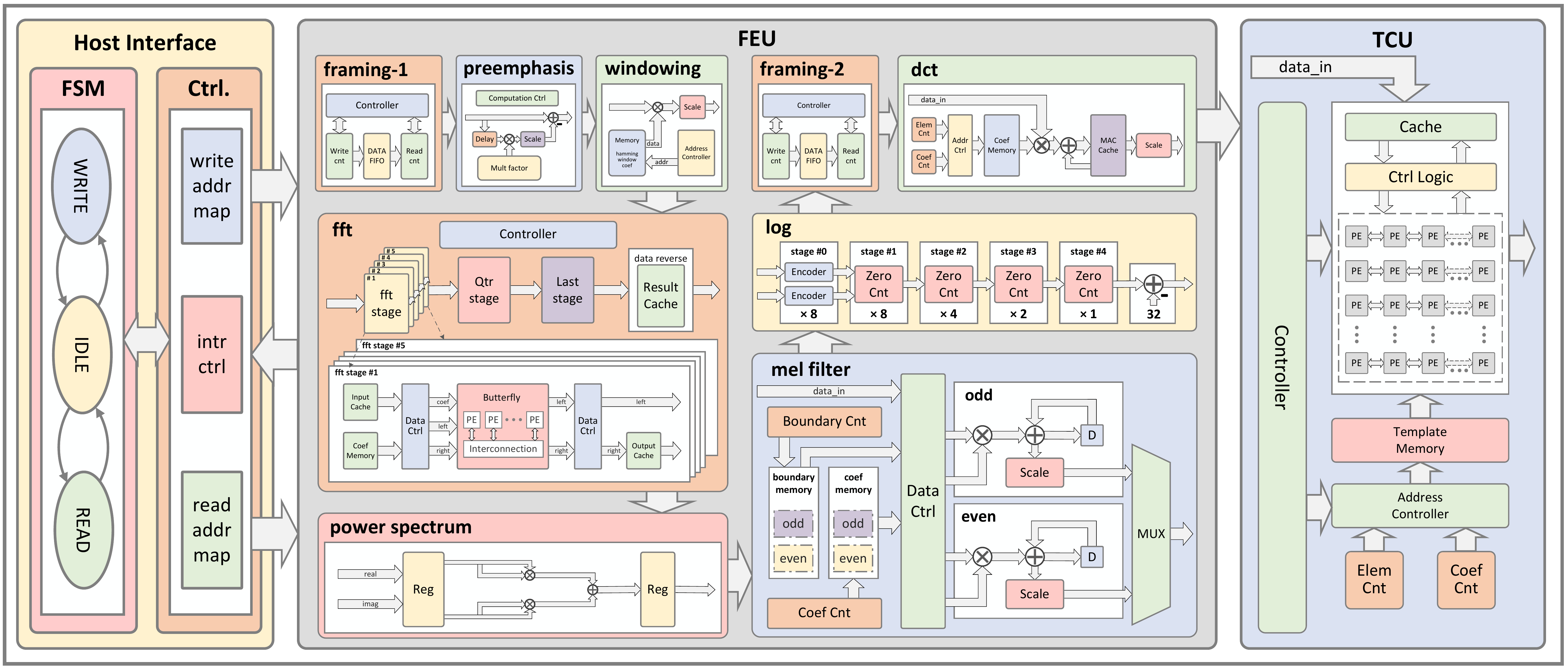}
\caption{Detailed architecture of KWS accelerator.}
\label{fig_kwsaccelerator}
\end{figure}

\subsection{KWS Accelerator}
The KWS accelerator, as shown in Fig.~\ref{fig_kwsaccelerator}, is a dedicated circuit implementing the optimized algorithm. It consists of the Feature Extraction Unit (FEU) and Template Classification Unit (TCU), aligned with the algorithm’s primary stages, and a Host Interface unit for seamless integration with the system bus. The accelerator aims to achieve high efficiency and real-time performance through parallel processing and low-complexity architectures.

\subsubsection{Feature Extraction Unit}
The FEU implements the optimized MFCC algorithm to extract features from incoming audio signals, utilizing a pipelined design to enable continuous processing with minimal latency. The VAD stage is not included in the FEU. The proposed accelerator is designed as a fully pipelined and streaming datapath. Integrating VAD would require additional zero-crossing computation, threshold control, buffering logic, and valid-frame selection, which would make the datapath less regular and increase the control overhead.

\paragraph{Framing-1}
Incoming 16-bit PCM audio data is buffered in a FIFO and segmented into frames based on configurable timing parameters, outputting one sample per cycle to synchronize with subsequent stages.

\paragraph{Pre-emphasis}
Each frame is filtered by approximating the 0.97 factor through integer operations (multiplying by 31 and right-shifting by five bits). The result is subtracted from the current sample before passing to Windowing.

\paragraph{Windowing}
Data is multiplied by a pre-stored Hamming window with coefficients scaled to 10-bit signed integers for efficient integer multiplication. The results are further scaled by a right shift of seven bits to ensure precision.

\paragraph{FFT}
A 128-point Decimation in Time (DIT) FFT is performed using a 7-stage pipeline, maximizing the throughput. The input data is divided into left and right halves and processed through hierarchical FFT stages (128, 64, 32, 8-point FFTs), concluding with 4-point and 2-point FFTs. Butterfly units are carried out using pre-stored twiddle factors from Coef Memory. The FFT output is reordered by a data reverse unit, producing 42-bit results (21 bits each for real and imaginary components).

\paragraph{Power Spectrum}
It is derived by squaring and summing the FFT output's real and imaginary parts, yielding 32-bit energy values for each frequency bin.

\begin{figure}[!h]
\centering
\includegraphics[width=0.6\linewidth]{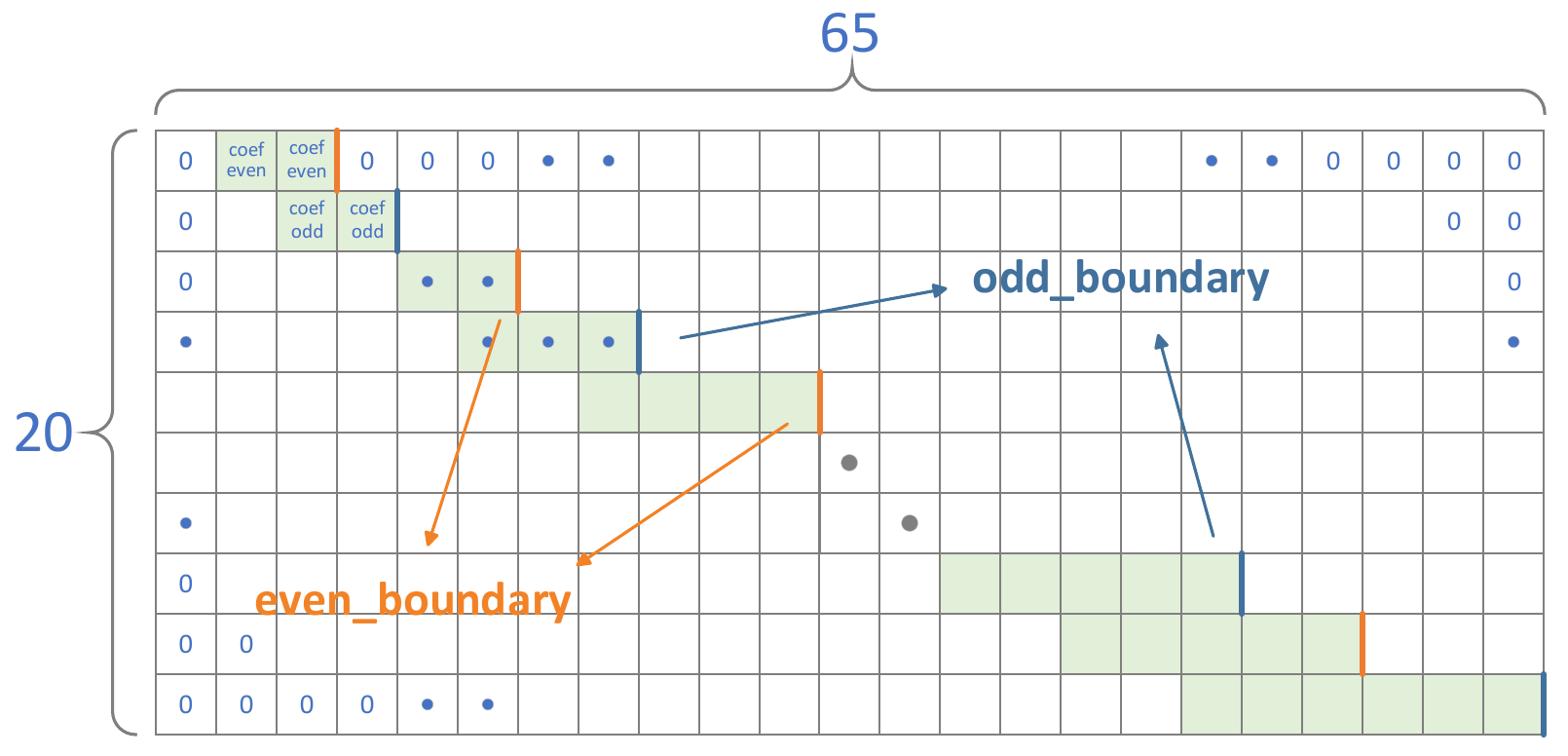}
\caption{Parameter sparsity of Mel Filter Bank.}
\label{fig_melfilter}
\end{figure}

\paragraph{Mel Filter}
The energy values are processed through 20 Mel-scale triangular filters with integer-scaled coefficients, where boundary parameters determine the number of operations per filter group. To improve efficiency, the sparsity of the 20 $\times$ 65 filter coefficients is utilized (Fig.~\ref{fig_melfilter}), with only non-zero coefficients and their boundary positions stored. This allows the Mel Filter to focus computations on effective coefficients, significantly reducing computational load and minimizing memory usage. Outputs alternate between odd and even filter groups and are appropriately scaled after filtering.

\begin{figure}[!b]
\centering
\subfloat[]{\includegraphics[width=0.4\linewidth]{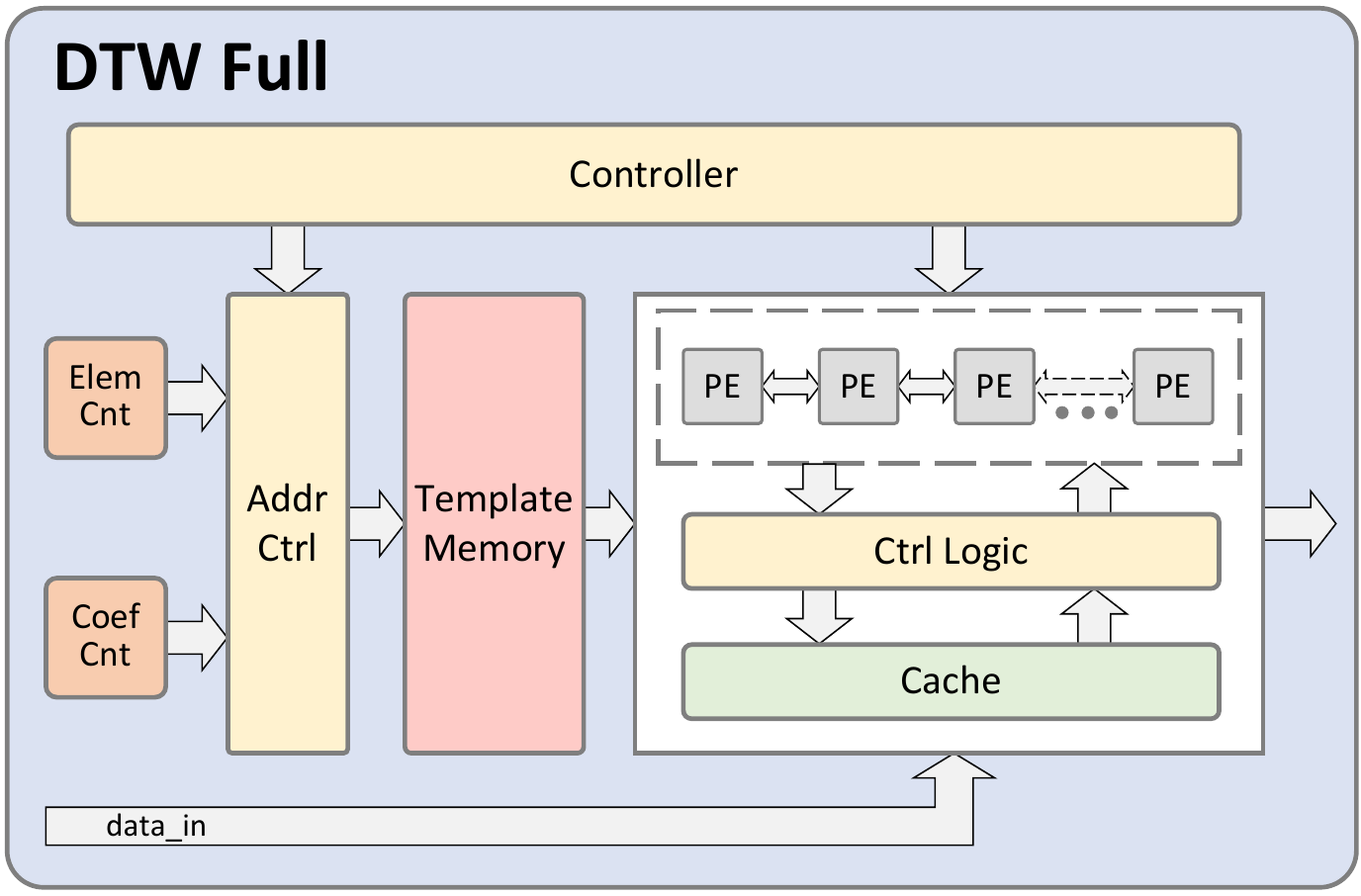}%
\label{fig_dtwfull}}
\hfil
\subfloat[]{\includegraphics[width=0.4\linewidth]{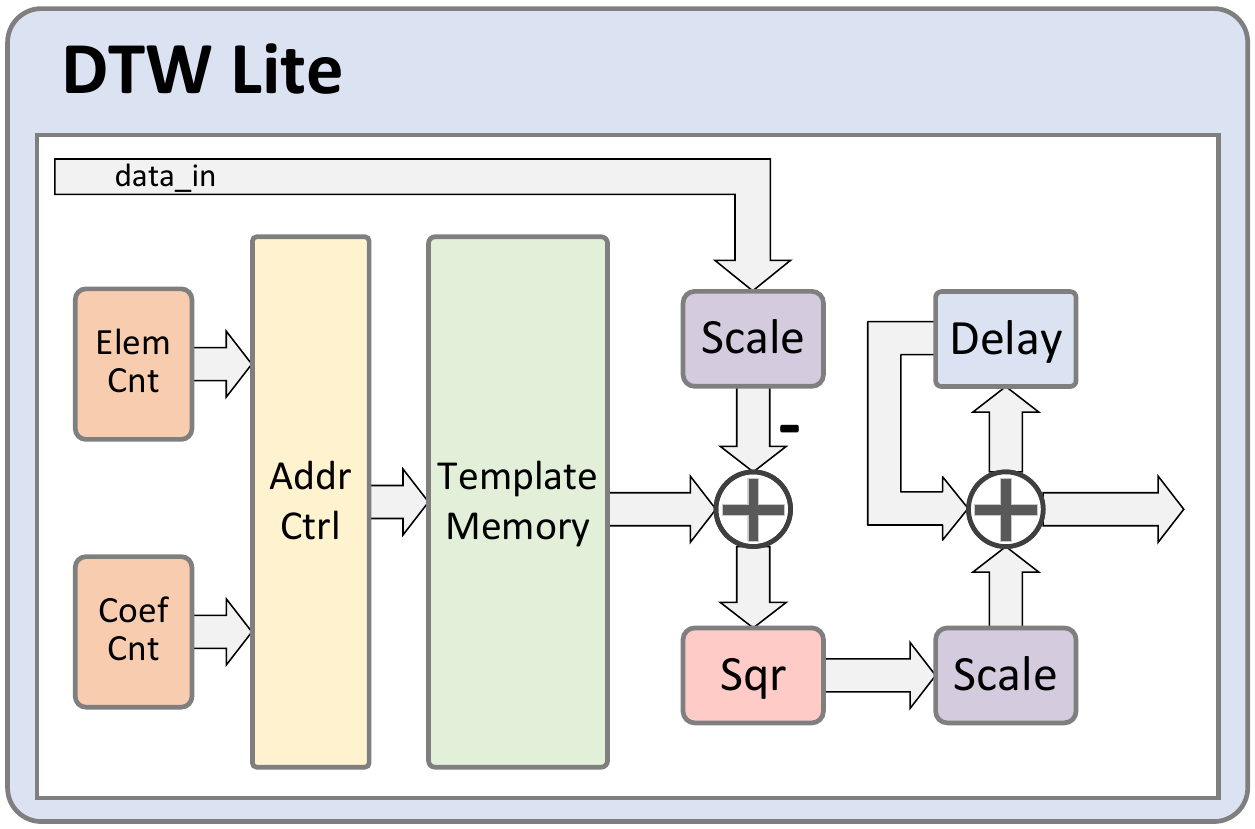}%
\label{fig_dtwlite}}
\caption{Architecture of DTW Unit. (a) Original full version. (b) Optimized lite version.}
\label{fig_dtw}
\end{figure}

\paragraph{Log}
Logarithmic compression is performed by approximating $\log_2 N$ through a multi-stage Leading Zero Count (LZC) \cite{zahir_2022_efficient} mechanism. The 32-bit input is divided into progressively smaller groups (e.g., 16 groups of 2 bits, then 8 groups of 3 bits), and the leading zeros are counted at each stage. The total count is subtracted from 32 to determine the position of the first ``1'', producing an 8-bit output that effectively approximates the log value while simplifying circuit design.

\paragraph{Framing-2}
Following the Log stage, the data is reframed and buffered in a FIFO, ensuring the output rate aligns with the DCT stage.

\paragraph{DCT}
It uses a pre-computed 20 $\times$ 13 integer-scaled matrix to generate 16-bit MFCC feature vectors. Instead of buffering the entire multi-frame $\times$ 20 matrix for vector multiplication, an optimized data flow processes each audio data point within 13 clock cycles. This approach minimizes regfile usage, reduces large buffer demands, and ensures high throughput, completing the computation for each frame in 19 $\times$ 13 + 13 cycles.

\paragraph{Dataflow in the FEU}
To clarify the data dimension transformations within the FEU, a 1-s audio segment is divided into 32 frames, each containing 128 data points (32 $\times$ 128). A 128-point FFT reduces this to 32 $\times$ 65 by exploiting conjugate symmetry. Subsequently, a 65 $\times$ 20 Mel filter matrix is applied, resulting in 32 $\times$ 20 outputs. Finally, the DCT stage processes these through a 20 $\times$ 13 matrix, yielding the final 32 $\times$ 13 MFCC feature vectors ready for classification.

\subsubsection{Template Classification Unit}
After extracting MFCC feature vectors, the TCU performs keyword detection using a VQ-DTW-based technique. During VQ training, templates for each target keyword are generated from a large dataset and stored in Template Memory. Upon receiving an MFCC feature vector, the TCU retrieves a corresponding template vector and applies DTW to compute distances. For a 1-s audio input with $n$ target keywords, the TCU processes a 16-bit 32 $\times$ 13 MFCC matrix and outputs $n$ 32-bit distances. These distances are compared against a preset threshold by the processor within SoC. In multi-keyword ($k_1$, ..., $k_n$) recognition, the system selects the keyword with the smallest distance (e.g., $k_n$). If the smallest distance is below the threshold, the corresponding keyword is detected; otherwise, no keyword is recognized.

Both full and lite DTW units are implemented to align with the algorithmic optimizations in Section~\ref{sect_algorithm}. The DTW Full unit, designed for higher flexibility (Fig.~\ref{fig_dtw} (a)), employs a configurable processing element (PE) array for forward distance calculations, supporting different levels of parallelism. However, this design entails complex control logic and significant buffering overhead. For scenarios with matching input and template lengths, the DTW Lite unit (Fig.~\ref{fig_dtw} (b)) offers a more efficient alternative. It calculates the 2-norm Euclidean distance between incoming MFCC vectors and stored templates, employing scaling, subtraction, squaring, and accumulation to determine the final distance. This streamlined approach reduces control complexity, minimizes buffer requirements, and improves throughput, making it ideal for parallel multi-keyword detection with minimal hardware cost. A comparison using a 40 nm technology at 50 MHz and 0.8 V demonstrates that the DTW Lite unit achieves significant efficiency gains, occupying only 0.002 $mm^2$ (an 84.2\% reduction) and consuming just 2.6 µW (a 99.2\% decrease) compared to DTW Full. These substantial improvements establish DTW Lite as a preferable choice for low-cost, always-on KWS applications.

\subsubsection{Host Interface}
The Host Interface features a finite state machine (FSM) and a control block to coordinate processor interactions with the KWS accelerator. The FSM translates processor bus transactions into operations for configuring internal FEU and TCU registers, while the control block handles address mapping and interrupt monitoring to ensure efficient data flow. By allowing the processor to configure the accelerator and retrieve results without waiting, this design prevents system blockage. An AHB-based interface from the AMBA standard \cite{amba} is employed, offering high performance and flexibility for integration into various edge SoCs.

\subsection{EchoChat SoC}
\subsubsection{Audio I/O Module}
In voice-driven applications, audio input and playback are typically handled by an audio codec chip that performs DAC, ADC, and multiple sampling rates. To ensure seamless integration with the SoC, we designed a flexible and configurable Audio I/O module supporting the industry-standard I2S interface. The module facilitates configuration and data transfer via the Arm APB interface, balancing performance and complexity. It also includes a FIFO block for buffering and an I2S transceiver for handling stereo PCM data in compliance with the I2S protocol.

\begin{figure}[!t]
\centering
\includegraphics[width=0.65\linewidth]{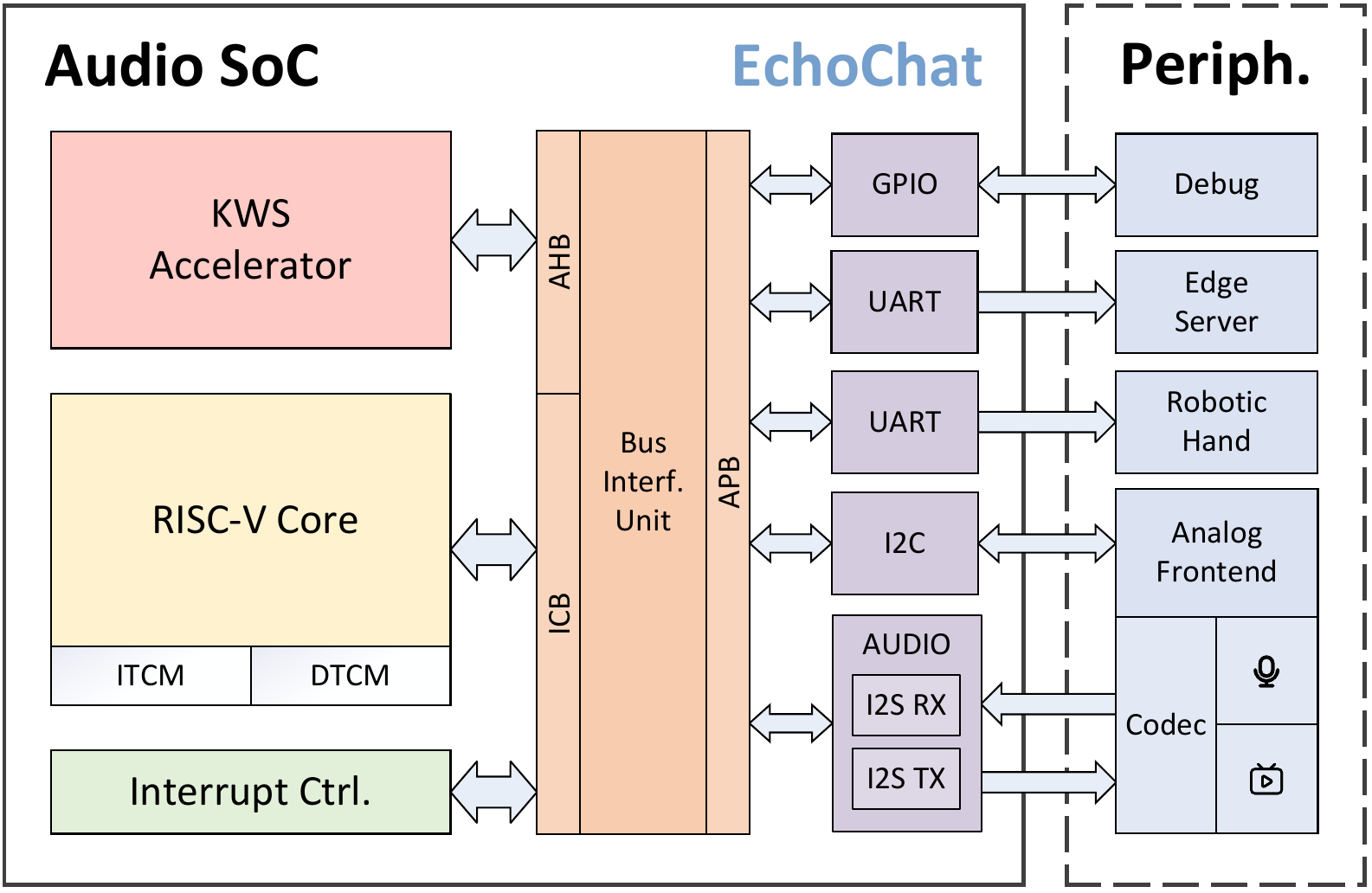}
\caption{Overall architecture of EchoChat SoC.}
\label{fig_soc}
\end{figure}

\subsubsection{SoC Architecture}
To advance our KWS system beyond basic keyword wake-up, we integrate it into the EchoChat SoC, enabling the recognition of multiple commands and more sophisticated voice interactions, which is essential for IoT applications like smart homes and intelligent vehicles. The EchoChat SoC is built upon the Nuclei E203 RISC-V Core \cite{e203_github}, a lightweight, ultra-low power processor with a 2-stage pipeline, tailored for embedded MCU-level applications.

As illustrated in Fig.~\ref{fig_soc}, the SoC is composed of six functional blocks. The KWS accelerator serves as a coprocessor, handling complex command detection tasks, while the E203 RISC-V Core manages overall control and data scheduling by executing instructions sequentially. The Interrupt Control unit manages system interrupts, and the Bus Interface Unit bridges Nuclei's Internal Chip Bus (ICB) with standard ARM AHB and APB buses for seamless data transfer. Peripheral modules include our custom Audio I/O interface along with essential components such as UART, GPIO, and I2C. External devices, including the Debug port, Edge Server, Robotic Hand, and AFE, further enable comprehensive voice interaction capabilities. This architecture achieves a compact yet highly integrated design by distributing tasks effectively: the RISC-V core handles control and preprocessing, the KWS accelerator performs intensive computations, and the Audio I/O module facilitates audio data processing. Together with peripheral support, these components work cohesively to enable intelligent voice-based interactions in embedded scenarios.

\section{Experimental Results}
\label{sect_experiment}
This section presents the experimental results covering algorithm optimization, hardware implementation, and system evaluation. First, we evaluate the impact of our algorithmic optimizations on an edge RISC-V processor. Then, an ASIC implementation of the proposed KWS accelerator and EchoChat SoC is developed using TSMC 40 nm technology, with post-layout simulations conducted to analyze performance, power, and area (PPA) metrics. These results are compared with SOTA KWS chips and IoT-oriented audio SoCs. Finally, we validate the system's real-world performance by deploying an FPGA prototype, building a complete hardware platform, and performing practical tests for voice interaction capabilities.

\subsection{Algorithm Optimization}
\subsubsection{Computation Time}
\begin{figure}[!t]
\centering
\subfloat[]{\includegraphics[width=0.37\linewidth]{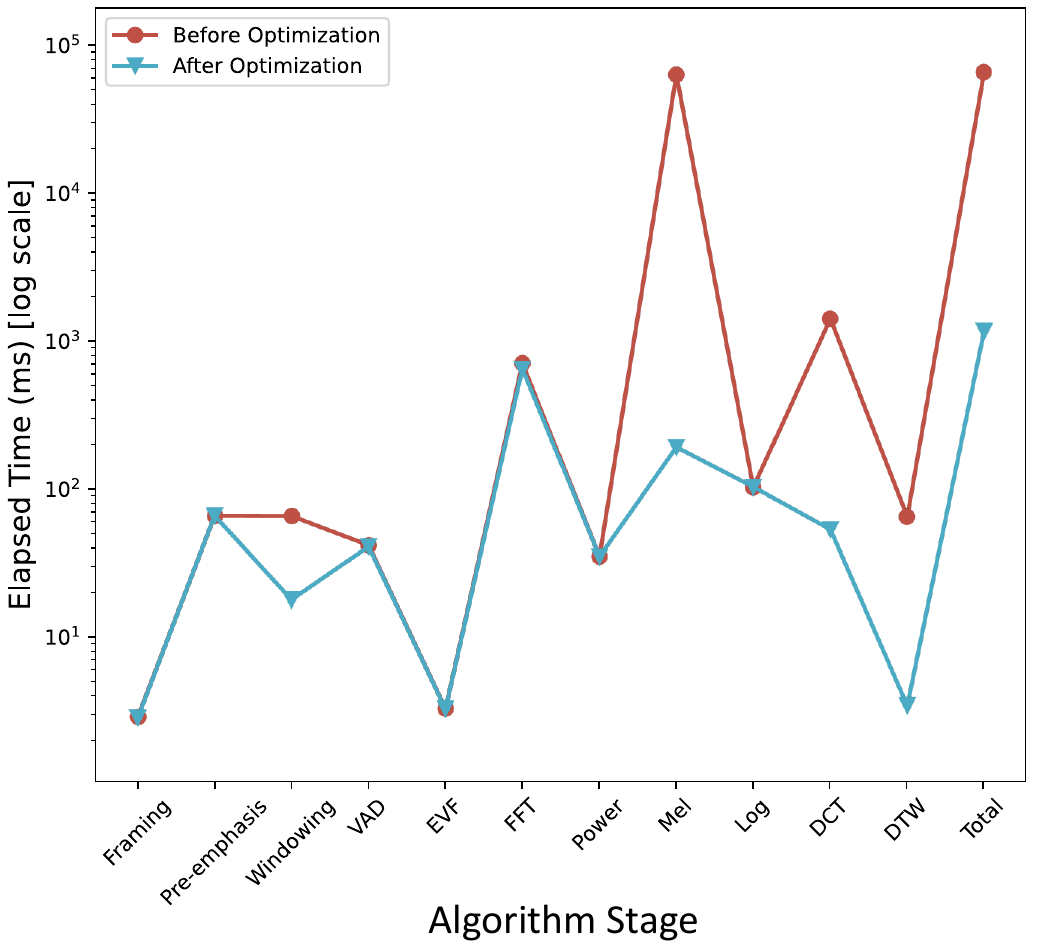}
\label{fig_elapsedtime}}
\hfil
\subfloat[]{\includegraphics[width=0.37\linewidth]{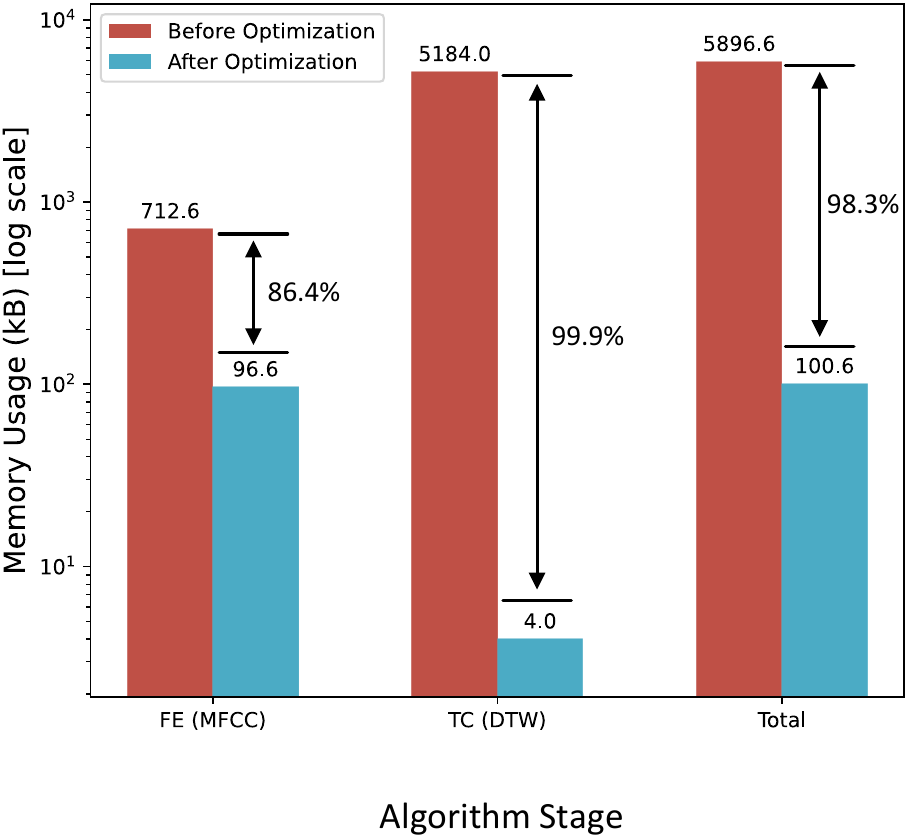}
\label{fig_memoryusage}}
\caption{Comparison before and after algorithm optimization. (a) Computation Time. (b) Memory Usage.}
\label{fig_algorithmcomparison}
\end{figure}

To evaluate the improvements in speed achieved by our optimizations (Section~\ref{sect_algorithm}), we test both the baseline and optimized algorithms on the E203 RISC-V processor, which is implemented on an FPGA (xc7a100tfgg484-2) running at 50 MHz. 1-second speech samples are used to measure computation time for each algorithm stage. The results, summarized in Table~\ref{tab_algorithmtime} and visualized in Fig.~\ref{fig_algorithmcomparison} (a), highlight substantial reductions in computation time. The FE stage achieves a 98.23\% reduction, while the TC stage sees a 94.67\% reduction, leading to an overall 98.2\% speedup of the KWS algorithm. Initially, processing a 1-s audio input on the E203 requires nearly 66 s, rendering it impractical for real-time applications. After optimization, the computation time is reduced to approximately 1 second, enabling real-time keyword recognition on edge processors. Notably, the Mel Filter Bank, which is previously the most time-consuming stage due to generating 20 sets of 65-point triangular filter at runtime, experienced a 99.7\% reduction through offline parameter optimization, representing the most significant improvement. Following optimization, the FFT stage becomes the most time-intensive due to numerous complex-number fp multiply-accumulate operations. In the TC stage, aggressive algorithm simplification reduces the DTW complexity from $O(n^2)$ to $O(n)$, resulting in an elapsed time of only 3.48 ms. This negligible processing time underscores the efficiency of our approach compared to DNN-based models.

\renewcommand{\arraystretch}{2}
\begin{table}[!t]
\caption{Computation time before and after algorithm optimization.\label{tab_algorithmtime}}
\vspace{4pt}
\centering
\resizebox{\textwidth}{!}{
\begin{tabular}{ccccccccccccc}
\hline
\multirow{2}{*}{Algorithm Stage} & \multicolumn{10}{c}{FE} & TC & \multirow{2}{*}{Total} \\ \cline{2-12}
& Framing & Pre-emphasis & Windowing & VAD & EVF & FFT & Power & Mel & Log & DCT & DTW &  \\ \hline
Before Optimization ($ms$) & 2.9 & 66.28 & 66.07 & 41.96 & 3.3 & 709.41 & 35.16 & 63201.87 & 103.27 & 1418.09 & 65.34 & 65713.65 \\
After Optimization ($ms$) & 2.87 & 66.41 & 18.01 & 41.08 & 3.3 & 648.44 & 35.16 & 192.2 & 103.58 & 53.59 & 3.48 & 1168.12 \\ 
Improvement & \multicolumn{10}{c}{98.23\%}  & 94.67\% & 98.2\% \\ \hline
\end{tabular}
}
\end{table}

\renewcommand{\arraystretch}{1.4}
\begin{table}[!t]
\caption{Accuracy results of the optimized KWS algorithm.\label{tab_accuracy}}
\vspace{4pt}
\centering
\resizebox{0.5\textwidth}{!}{
\begin{tabular}{cccccc}
\hline
Task & Method & Precision & Accuracy & Macro-F1 & $\Delta$Acc\textsuperscript{a} \\ 
\hline
\multirow{4}{*}{7 keywords} 
& DTW & fp32 & 86.8\% & 86.16\% & -- \\
& DTW & int8 & 86.1\% & 85.35\% & -0.7\% \\
& DTW Lite & fp32 & 77.4\% & 76.18\% & -9.4\% \\
& DTW Lite & int8 & 76.8\% & 75.53\% & -10.0\% \\
\hline
\multirow{4}{*}{3 keywords} 
& DTW & fp32 & 93.4\% & 93.13\% & -- \\
& DTW & int8 & 93.3\% & 93.00\% & -0.1\% \\
& DTW Lite & fp32 & 86.8\% & 85.72\% & -6.6\% \\
& DTW Lite & int8 & 87.0\% & 85.95\% & -6.4\% \\
\hline
\multirow{4}{*}{Binary task} 
& DTW & fp32 & 92.9\% & 92.70\% & -- \\
& DTW & int8 & 93.2\% & 93.01\% & +0.3\% \\
& DTW Lite & fp32 & 88.3\% & 88.08\% & -4.6\% \\
& DTW Lite & int8 & 88.9\% & 88.65\% & -4.0\% \\
\hline
\multicolumn{6}{l}{\footnotesize \textsuperscript{a} $\Delta$Acc is calculated relative to the DTW-fp32 result under the same task.}
\end{tabular}
}
\end{table}

\subsubsection{Memory Usage}
To assess the memory efficiency of our algorithm, we analyze the memory requirements of both the FE and TC stages for processing 1-s audio inputs. By examining data structures, memory allocations, and array accesses, memory usage is estimated before and after optimization, as shown in Fig.~\ref{fig_algorithmcomparison} (b). The original algorithm requires 5896.6 kB of memory, making it unsuitable for most low-end embedded devices. After optimization, FE memory usage is reduced by 86.4\%, and TC by 99.9\%, lowering the total memory requirement to just 100.6 kB—a 98.3\% reduction. In particular, the TC stage initially relies on a large 416 $\times$ 416 matrix for storage and computation, consuming 5184 kB (88\% of total memory). Through algorithm simplification,  TC now performs element-wise calculations on two 32 $\times$ 13 matrices, reducing its memory footprint to just 4 kB (4\% of total usage). This low memory requirement highlights a clear advantage over DNN-based classifiers.

\subsubsection{Accuracy}
The accuracy is evaluated using a Python model trained and tested on the Google Speech Commands Dataset (GSCD) \cite{warden_2018_speech}, a widely used public dataset for KWS research. The GSCD contains 65,000 1-s audio clips across 30 keyword classes spoken by multiple users. Before MFCC extraction, each utterance is converted into a fixed-length segment by truncation or zero-padding, and an energy-based onset alignment is applied to reduce the influence of leading silence and speech-start offsets. A small numerical floor is also added before the logarithmic compression of Mel energies to avoid unstable MFCC values from low-energy frames. Features are then extracted using the FE algorithm. In the TC stage, keyword-wise k-means codebooks are trained offline from the MFCC sequences, and the nearest top-2 codebook distances are averaged to obtain the class-level distance during recognition. A threshold-guided technique is adopted during training, dynamically adjusting thresholds based on the template distribution to achieve near-optimal performance. We evaluate the optimized algorithm under three settings: a 7-keyword task (``forward'', ``happy'', ``learn'', ``off'', ``six'', ``stop'', and ``two''), a 3-keyword task (``learn'', ``six'', and ``stop''), and a binary task (``stop'' vs. unknown). Meanwhile, we conduct ablation experiments on the key optimizations, including DTW Lite and int8 quantization. As shown in Table~\ref{tab_accuracy}, the DTW version achieves 86.8\%, 93.4\%, and 92.9\% accuracy on the 7-keyword, 3-keyword, and binary tasks using fp32 computation, respectively. The corresponding int8 results are 86.1\%, 93.3\%, and 93.2\%, with an absolute difference within 0.7\%, indicating that our quantization has limited impact on accuracy. The DTW Lite version shows lower accuracy, especially for the 7-keyword task, but offers a more hardware-friendly solution. Although the accuracy is slightly lower than DNN-based approaches \cite{shan_2023_aad-kws,li_2021_ns-fdn}, the results demonstrate a favorable trade-off between accuracy, computation time, and memory usage. This balance highlights our algorithm's suitability for low-end embedded devices, where the high resource demands of DNN-based methods often make them impractical.

\begin{figure}[!b]
\centering
\subfloat[]{\includegraphics[width=2.2in]{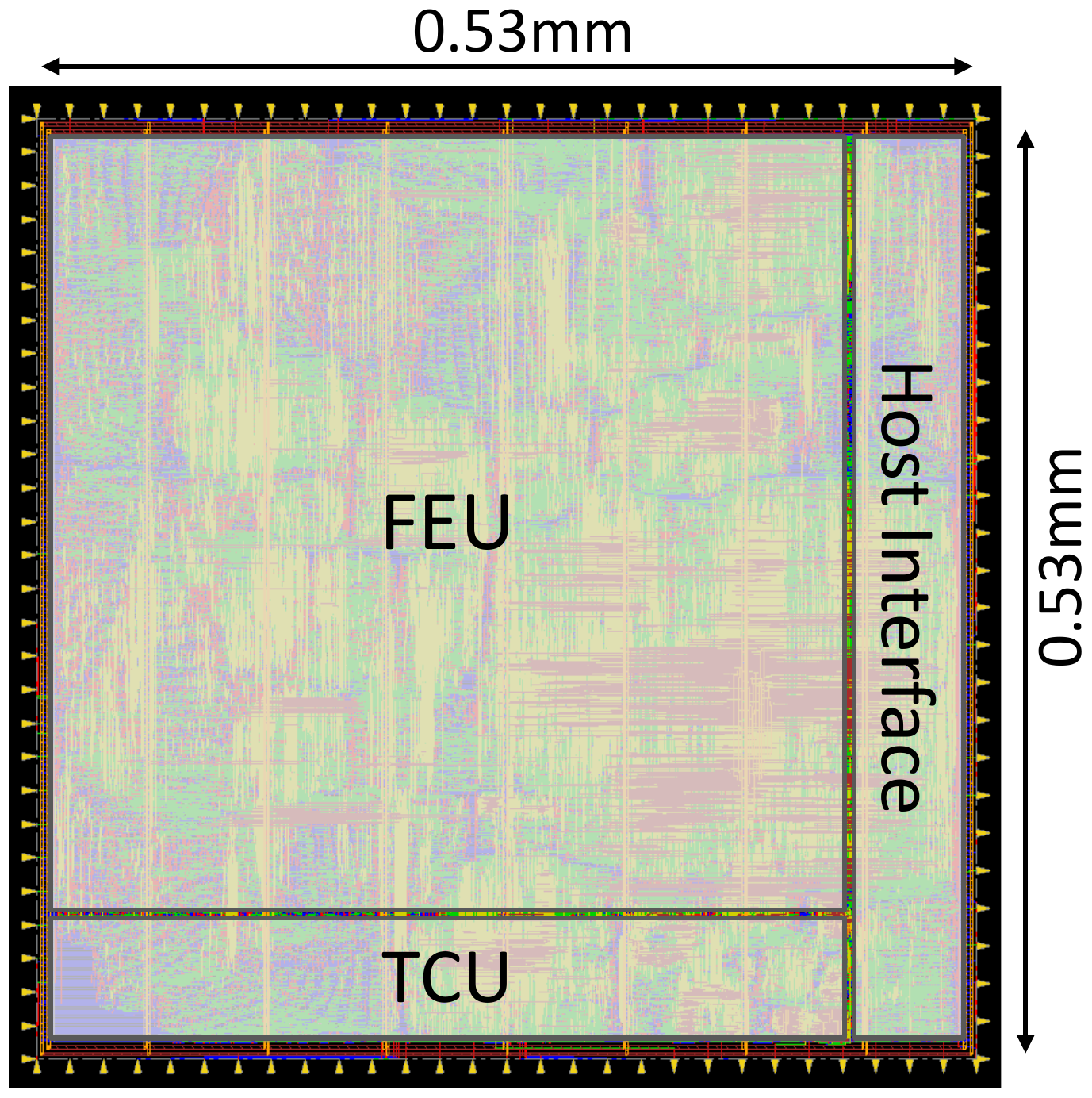}%
\label{fig_kwslayout}}
\hfil
\subfloat[]{\includegraphics[width=2.45in]{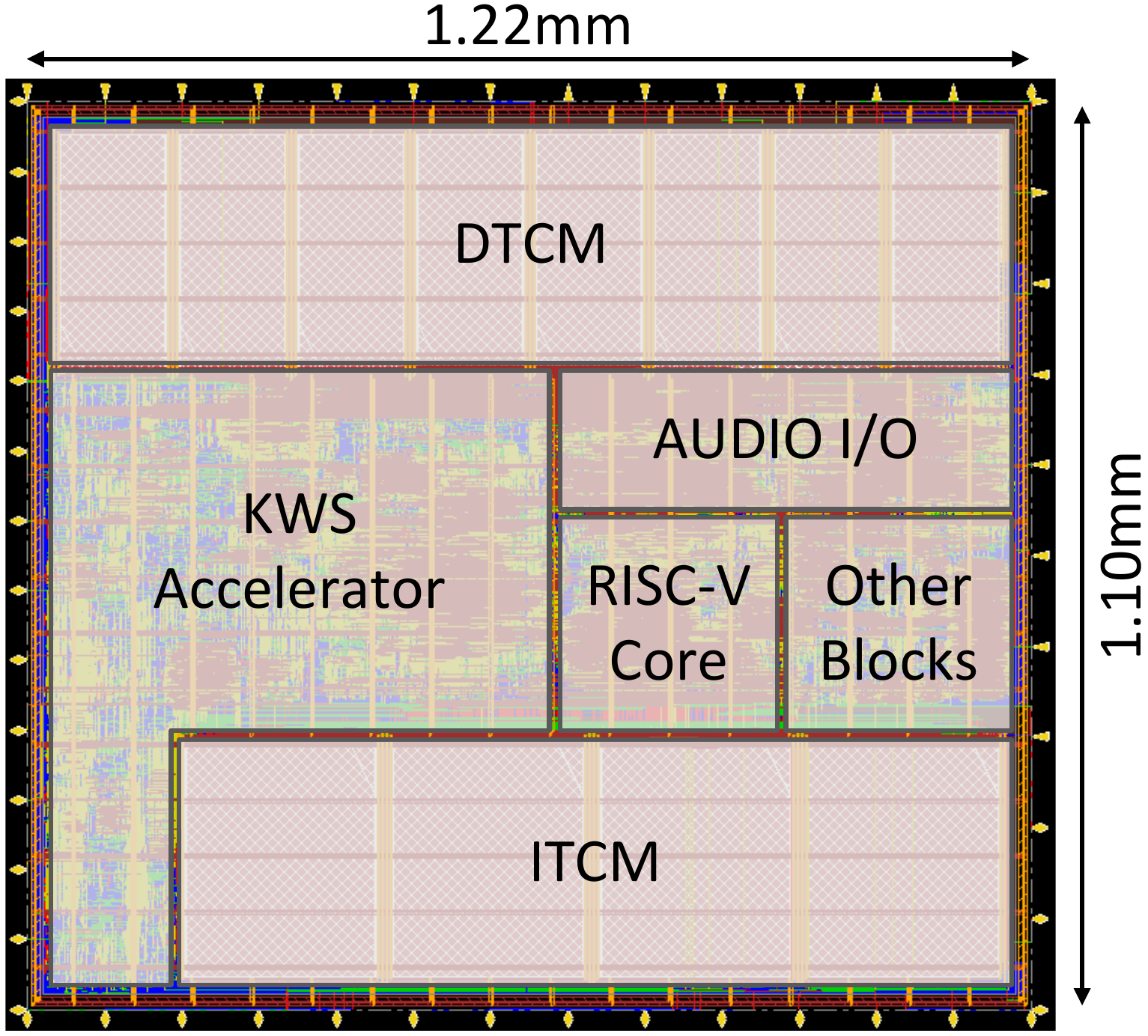}%
\label{fig_soclayout}}
\caption{(a) Core layout of KWS accelerator. (b) Core layout of EchoChat SoC. Other Blocks include Interrupt Control, Bus Interface and Peripheral units.}
\label{fig_layout}
\end{figure}

\renewcommand{\arraystretch}{2}
\begin{table}[!t]
\caption{Detailed PPA result of the KWS accelerator.\label{tab_kwsppa}}
\vspace{4pt}
\centering
\resizebox{\textwidth}{!}{
\begin{tabular}{ccccccccccccc}
\hline
\multirow{2}{*}{Circuit Stage} & \multicolumn{9}{c}{FEU} & TCU & Host Interf. & \multirow{2}{*}{Total\textsuperscript{d}} \\ \cline{2-12}
& Framing-1 & Pre-emphasis & Windowing & FFT & Power\textsuperscript{a} & Mel\textsuperscript{b} & Log & Framing-2 & DCT & DTW & AHB &  \\ \hline
Latency ($periods$) & 506 & 1 & 1 & 353 & 2 & 3 & 1 & 63 & 247 & 13 & 2 & 1192 \\ 
Power ($\mu W$) & 0.31 & 0.02 & 0.05 & 26.5 & 0.15 & 0.36 & 0.01 & 0.06 & 0.72 & 0.03 & 0.12 & 28.33 \\
Area ($\mu m^2$)\textsuperscript{c} & 10590.88 & 239.38 & 718.12 & 201391.82 & 2249.81 & 5318.11 & 122.95 & 1303.42 & 4534.89 & 1891.71 & 799.97 & 229161.06 \\ \hline
\multicolumn{13}{l}{\footnotesize \textsuperscript{a} Power stands for Power Spectrum. \textsuperscript{b} Mel stands for Mel Filter. \textsuperscript{c} Area refers to the size of standard cells. \textsuperscript{d} The accelerator PPA is reported at 400 kHz.}
\end{tabular}
}
\end{table}

\begin{figure}[!t]
\centering
\includegraphics[width=0.9\linewidth]{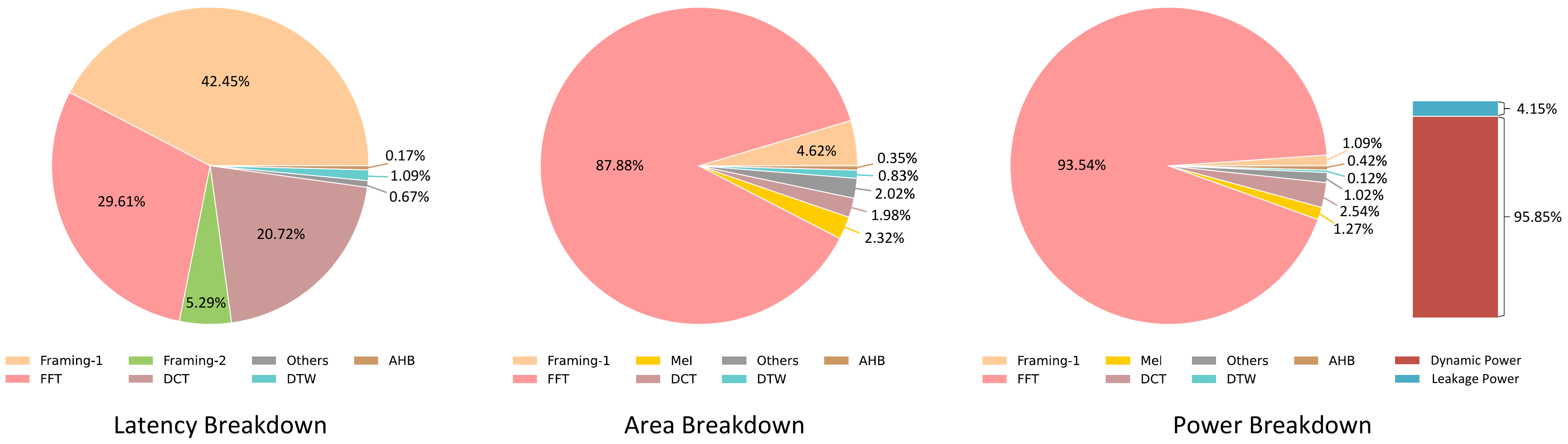}
\caption{Detailed PPA breakdown of the KWS accelerator.}
\label{fig_ppabreakdown}
\end{figure}

\subsection{Hardware Implementation}
\subsubsection{KWS Accelerator}
The KWS accelerator, with a core layout of 0.53 mm $\times$ 0.53 mm (Fig.~\ref{fig_layout} (a)), operates at 400 kHz to balance latency, dynamic, and leakage power. Simulated under 0.8 V, 125 °C, and SS corner, its PPA results are detailed in Table~\ref{tab_kwsppa} and Fig.~\ref{fig_ppabreakdown}. Latency is measured in clock cycles required to process one speech frame. For a 1-s audio input split into 32 frames, the latency for each block (Framing, FFT, etc.) is calculated, considering overlapping pipeline periods. Additionally, power consumption for the entire KWS inference (32 frames) is estimated, and block areas are assessed using standard cells.

The highest latency (42.45\%) comes from the Framing-1 stage, primarily due to data reorganization from the Host Interface, closely tied to write latency. Following this are the FFT and DCT stages, which involve substantial data buffering and indexing. The application of Lite optimization reduces DTW latency to an impressive 13 cycles, achieving a total latency of 1192 cycles (2.98 ms per frame). This performance is significantly faster than previous works, such as 100 ms in \cite{bernardo_2020_ultratrail}, 29.5 ms in \cite{shan_2023_aad-kws}, and 16 ms in \cite{yang_2024_5-mw}. The FFT block consumes 26.5 µW and occupies 0.2 mm$^2$, contributing 93.54\% of power and 87.88\% of area due to its 7-stage pipeline. To reduce dynamic and leakage power, clock gating and power gating techniques are applied, respectively. With a total power consumption of 28.33 µW, the KWS accelerator is in the lowest third of works surveyed in \cite{giraldo_2021_hardware}, outperforming ASIC ($10^4$ µW) \cite{dbouk_2020_keyram,kao_2020_rnnaccel,shah_2015_fixed-point} and MCU-based works ($10^5$ µW) \cite{zhang_2018_hello,fernandez-marques_2018_on-the-fly}. In terms of area, the accelerator measures 0.23 mm$^2$ (standard cell) and 0.28 mm$^2$ (core), making it the smallest among three 40 nm implementations \cite{wang_2019_flexible,shah_2015_fixed-point,bang_2017_288uw}, which range from 1 mm$^2$ to 10 mm$^2$. Overall, the proposed accelerator offers a low-cost, energy-efficient solution for keyword spotting.

\subsubsection{EchoChat SoC}
The EchoChat SoC features a compact core layout of 1.22 mm $\times$ 1.10 mm (Fig.~\ref{fig_layout} (b)), with the KWS accelerator, Audio I/O module, and Other Blocks strategically placed around the RISC-V Core to minimize datapath latency. Operating at 50 MHz—typical for embedded platforms like the 48 MHz ARM Cortex-M0 \cite{zhang_2018_hello}—and simulated at 0.8 V, 125 °C, and SS corner, its implementation results are summarized in Table~\ref{tab_socppa}. The E203 RISC-V Core in the design occupies a logic area of only 0.02 mm$^2$, with an additional 128 kB of SRAM. This compact footprint meets computational and control needs while minimizing area. Notably, the system excludes on-chip memory in other units, reducing both memory access energy and latency. With the KWS accelerator, the SoC processes 1-s audio in just 0.4 ms—a remarkable 99.97\% reduction in latency compared to the standalone E203 processor’s 1.2 s (Table~\ref{tab_algorithmtime}). Furthermore, leveraging the Audio I/O module, EchoChat seamlessly combines multi-keyword recognition with voice interaction, significantly enhancing its practicality for IoT applications.

\renewcommand{\arraystretch}{2}
\begin{table}[!h]
\caption{ASIC implement results of EchoChat SoC.\label{tab_socppa}}
\vspace{4pt}
\centering
\resizebox{0.65\textwidth}{!}{
\begin{tabular}{cccccc}
\hline
 & RISC-V Core & KWS Accelerator & Audio I/O & Other Blocks & Total\textsuperscript{a} \\ \hline
Power ($mW$) & 1.07 & 7.55 & 3.0 & 0.78 & 12.4 \\
Area ($mm^2$)\textsuperscript{b} & 0.64\textsuperscript{c} & 0.29 & 0.1 & 0.03 & 1.06 \\ \hline
\multicolumn{6}{l}{\footnotesize \textsuperscript{a} The SoC PPA is reported at 50 MHz. \textsuperscript{b} Area refers to the size of cells, including the size of memory macros.} \\ [-0.35cm]
\multicolumn{6}{l}{\footnotesize \textsuperscript{c} RISC-V Core's 0.64 mm$^2$ includes 0.62 mm$^2$ for memory (ITCM, DTCM) and 0.02 mm$^2$ for logic.}
\end{tabular}
}
\end{table}

\subsection{Comparison With State-of-the-Art Works}
\subsubsection{KWS Accelerator}
Table~\ref{tab_kwssota} compares our accelerator with recent SOTA KWS works. While some designs prioritize higher accuracy using DNN-based algorithms (e.g., CNN \cite{bernardo_2020_ultratrail,shan_2023_aad-kws} and RNN \cite{yang_2024_5-mw,giraldo_2019_18mw,li_2021_ns-fdn}), our work focuses on optimizing latency, power consumption, and area—key factors for low-end embedded applications. In terms of area, our design is the smallest, just 1/6 of \cite{yang_2024_5-mw} and \cite{li_2021_ns-fdn}, thanks to the elimination of on-chip memory, which is heavily relied upon by DNN-based approaches. Our 2.98 ms latency is the second lowest among the compared works, trailing only \cite{li_2021_ns-fdn}, which leverages near-sensor mixed-signal computation. Despite using an older 40 nm process, our processing speed is 54× faster than \cite{yang_2024_5-mw} and 21× faster than \cite{bernardo_2020_ultratrail} after frequency normalization. Regarding power consumption, a direct comparison is limited due to different technologies and operating conditions. For a simple comparison, although \cite{li_2021_ns-fdn} achieves lower latency, our work consumes 1/4 of the power of it. Moreover, our design shows a significant advantage over works \cite{dbouk_2020_keyram,kao_2020_rnnaccel,shah_2015_fixed-point} consuming $10^4$-order µW. Overall, our design offers ultra-low latency, low power, and minimal area, making it well-suited for embedded keyword spotting applications.

\renewcommand{\arraystretch}{2}
\begin{table}[!b]
\caption{Comparison with State-of-the-Art KWS work.\label{tab_kwssota}}
\vspace{4pt}
\centering
\resizebox{\textwidth}{!}{
\begin{tabular}{ccccccc}
\hline
 & TCAD'20 \cite{bernardo_2020_ultratrail} & JSSC'23 \cite{shan_2023_aad-kws} & JSSC'24 \cite{yang_2024_5-mw} & TCASI'21 \cite{li_2021_ns-fdn} & VLSI'19 \cite{giraldo_2019_18mw} & Our accelerator\textsuperscript{c} \\ \hline
Technology & 22 nm & 28 nm & 28 nm & 65 nm & 65 nm & 40 nm  \\ 
Algorithm & MFCC+TC-ResNet & MFCC+DSCNN & MFCC+Skip-RNN & MFCC+GRU & MFCC+LSTM & MFCC+VQ-DTW  \\
Voltage ($V$) & 0.8 & 0.4 & 0.65 & 1.2 & 0.6 & 0.8  \\
Frequency ($kHz$) & 250 & 200 & 4000 & -- & 250 & 400  \\ 
On-Chip SRAM ($kB$) & 74.13 & 3.6 & 18 & 0.625 & 105 & --  \\ 
Power ($\mu W$) & 8.2 & 0.8 & 1.48 & 122.3 & 18.3 & 28.33 \\ 
Area ($mm^2$)\textsuperscript{a} & 0.2 & 0.24 & 0.8 & 4.38 & 2.56 & 0.28 \\
Normalized Area\textsuperscript{b} & 2.36 & 1.75 & 5.83 & 5.92 & 3.46 & 1 \\ 
Latency ($ms$) & 100 & 29.5 & 16 & 0.21 & 16 & 2.98 \\ \hline
\multicolumn{7}{l}{\footnotesize \textsuperscript{a} Area refers to the core layout size. \textsuperscript{b} Normalized Area = $Area / F^2$, where F is the minimum feature size (e.g., F = 0.04 $\mu$m for a 40 nm technology).}\\ [-0.35cm]
\multicolumn{7}{l}{\footnotesize \textsuperscript{c} Our accelerator results are based on post-layout simulation.}
\end{tabular}
}
\end{table}

\renewcommand{\arraystretch}{2}
\begin{table}[!t]
\caption{Comparison with IoT-oriented audio SoC work.\label{tab_socsota}}
\vspace{4pt}
\centering
\resizebox{0.8\textwidth}{!}{
\begin{tabular}{ccccc}
\hline
 & JSSC'23 \cite{tambe_2023_16-nm} & JSSC'24 \cite{fan_2024_aimmi} & DAC'23 \cite{dong_2023_model-specific} & EchoChat\textsuperscript{b} \\ \hline
\multirow{2}{*}{Application} & Speech Denoising, & Audio Compression, & Keyword Spotting, & Keyword Spotting, \\ [-0.1cm]
 & Speech Recognition & Face Detection & Image Classification & Voice Interaction \\ 
\multirow{2}{*}{Architecture} & Cortex-A53, & Cortex-M0, & Cortex-M0, & E203 RISC-V, \\ [-0.1cm]
 & ML Accel. & Neural Engine & DSP, AI Engine & Audio I/O, KWS Accel.  \\ 
Technology & 16 nm & 22 nm & 55 nm & 40 nm  \\ 
Voltage ($V$) & 0.8 & 1.0 & 1.2 & 0.8  \\ 
Frequency ($MHz$) & 573 & 70 & 50 & 50 \\ 
On-Chip Memory ($kB$) & 10035.2 & 4075.5 & 300 & 128 \\ 
Power ($mW$) & 227 & 3.84 & 26 & 12.4 \\ 
Area ($mm^2$) & 21.8 & 12 & -- & 1.34 \\ 
Latency ($ms$) & 15 & 2000\textsuperscript{a} & 50.7 & 0.4 \\ \hline
\multicolumn{5}{l}{\footnotesize \textsuperscript{a} This latency is reported at 2.5 MHz clock. \textsuperscript{b} EchoChat results are based on post-layout simulations.}
\end{tabular}
}
\end{table}

\subsubsection{EchoChat SoC}
We leverage the scalability of the VQ algorithm to enable multi-keyword spotting and design a highly integrated SoC, extending its capabilities to voice interaction and assistance. A comparison with recent IoT-targeted audio SoCs is shown in Table~\ref{tab_socsota}. Due to differences in technology, operating conditions and on-chip components, only a broad comparison is possible. While \cite{tambe_2023_16-nm} and \cite{fan_2024_aimmi} incorporate large on-chip memories (9.8 MB and 3.98 MB), our SoC requires only 128 kB of processor memory, minimizing area. Despite using older technology and operating at a lower frequency, EchoChat achieves the lowest latency, smallest area, and second-lowest power consumption among the compared works, making it ideal for edge intelligence in IoT applications.

\renewcommand{\arraystretch}{1.5}
\begin{table}[!b]
\caption{Resource utilization of FPGA prototype.\label{tab_fpgaeval}}
\vspace{4pt}
\centering
\resizebox{0.5\textwidth}{!}{
\begin{tabular}{cccc}
\hline
 & \multirow{2}{*}{Available} & \multicolumn{2}{c}{Utilization} \\ \cline{3-4}
 & & EchoChat SoC & KWS Accelerator \\ \hline
LUT & 63400 & 23779 & 11287 \\ 
LUTRAM & 19000 & 1187 & 823 \\ 
FF & 126800 & 25022 & 14562  \\ 
BRAM & 135 & 37 & 5 \\ 
DSP & 240 & 45 & 45 \\ 
IO & 285 & 37 & -- \\ \hline
\end{tabular}
}
\end{table}

\begin{figure}[!t]
\centering
\includegraphics[width=0.5\linewidth]{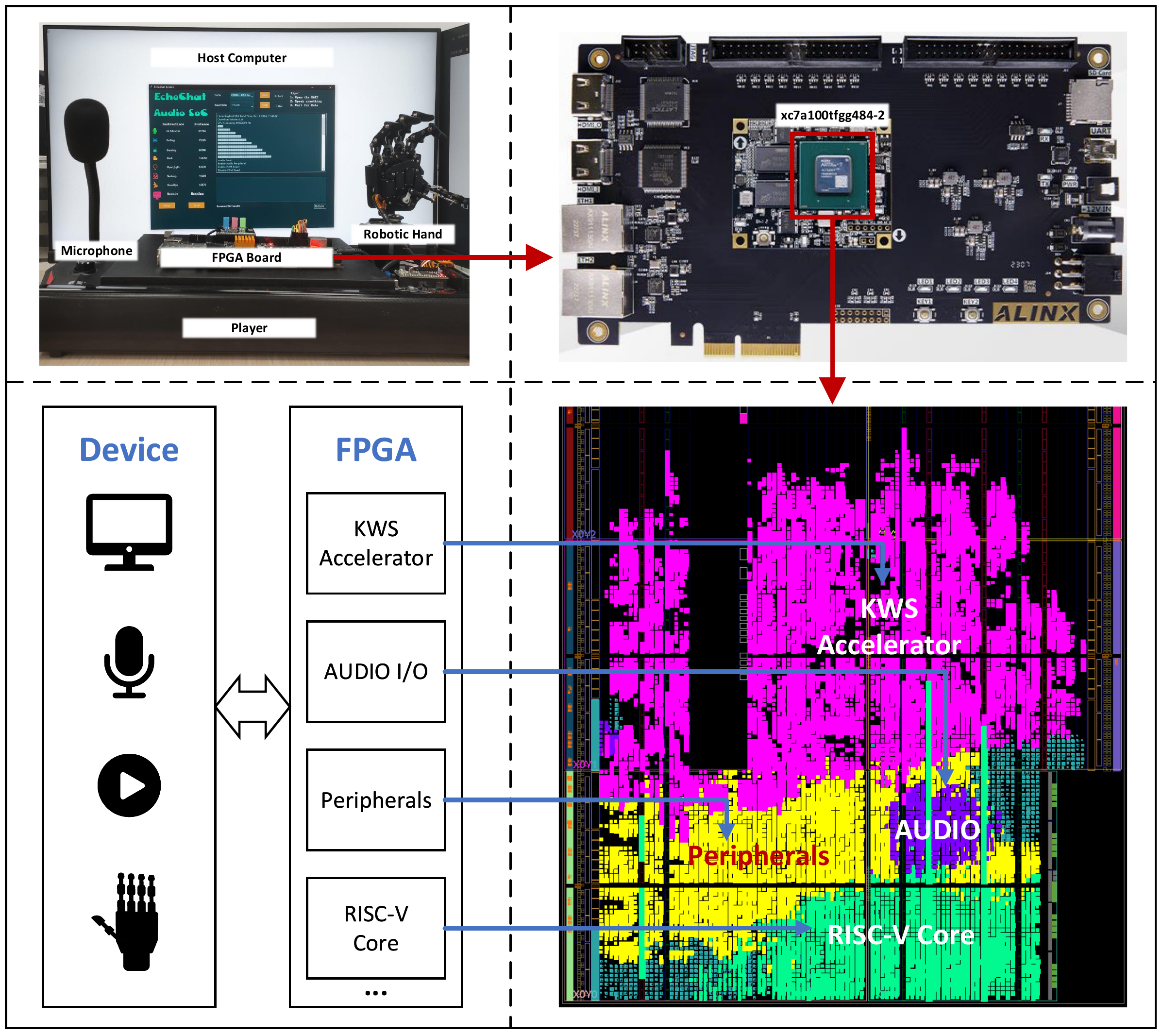}
\caption{Hardware evaluation platform (top left), evaluation board with Artix-7 FPGA (top right), illustration of evaluation platform (bottom left), and FPGA post-implementation layout (bottom right).}
\label{fig_board}
\end{figure}

\subsection{System Evaluation}
The EchoChat prototype is implemented on an AMD Artix-7 FPGA (xc7a100tfgg484-2), with resource utilization detailed in Table~\ref{tab_fpgaeval}. The evaluation platform, shown in Fig.~\ref{fig_board}, comprises a PCB with FPGA and audio codec, a host computer, microphone, player, and uHand2.0 robotic hand \cite{uhand}. The ALINX AX7103 FPGA board is used with a WM8731 codec connected via a socket. For speech testing, we select seven commands, recorded in a dataset of 300 audio samples, including English phrases (``Hi, EchoChat,'' ``Turn the light on''), Chinese phrases (``ji xie shou, tiao wu,'' ``hao de, mei shi le''), duck quacking, and background noise. These commands emulate typical use cases like system wake-up, home appliance control, robotic hand gestures, system disable, animal sounds, and common environments (no command). During testing, the AFE captures and encodes speech, which is processed on the FPGA for command recognition. Results are displayed on the host computer, while responses are delivered via the player and executed by the uHand2.0 and LED. 

The system shows stable performance across multiple tests, achieving an average recognition accuracy of 84.3\% over the seven commands. Among them, the recognition accuracies of ``Hi, EchoChat'' and the duck quacking command reach 86.7\% and 93.3\%, respectively, and the false-trigger rate under environmental noise is below 3.5\%. For latency, acquiring a 1-s voice input takes 1.04 s on average, while the command-recognition stage only requires 0.003 s. The average latency for 1-s voice feedback is 1.15 s. These results show that the proposed EchoChat prototype can provide reliable command recognition and real-time voice interaction.

\section{Conclusion}
\label{sect_conclusion}
This paper proposes an energy-efficient KWS accelerator with ultra-low latency, low power, and compact area, integrated into the EchoChat SoC for intelligent voice interaction in IoT applications. Algorithmic optimizations achieve a 98.3\% reduction in memory usage and a 98.2\% improvement in computation speed, while circuit-level enhancements, including pipelining, approximation, sparsity, and aggressive diagonal computation, further enhance efficiency. The accelerator, post-layout simulated in a 40 nm CMOS process, features a compact area, low latency and low power among SOTA works. The EchoChat stands out in memory efficiency, latency, and area, outperforming other IoT-oriented audio SoCs. Finally, an FPGA prototype and evaluation platform are built, demonstrating real-time, low-cost, on-device voice interaction.

Moving forward, we envision designing a high-performance accelerator that can be seamlessly integrated with the current work for heterogeneous computing, which will enable advanced edge voice processing in complex environments.

\section{Acknowledgment}
\label{acknowledgement}
This work was supported by the National Key Research and Development Program, China, under Project No.2023YFB4403805.

% \appendix
% \section{Example Appendix Section}


%%       \cite{<label>} ==> [1]

%%

\bibliographystyle{elsarticle-num} 
\bibliography{IEEEabrv,References}

\end{document}